\documentclass[aps,twocolumn,10pt]{revtex4-2}
\usepackage{amsmath,amsfonts,amssymb}
\usepackage{natbib}
\usepackage{etoolbox}
\usepackage{graphicx}
\usepackage{mathrsfs}
\usepackage{bm}
\usepackage{enumerate}
\usepackage{textcomp}
\usepackage[colorlinks=true,linkcolor=blue,citecolor=blue, linktocpage=true]{hyperref}

\begin{document}
\title{Crystalline eigenstates of a quantum piecewise-linear map on the torus}
\author{Hua Yan}
\email{yanhua.research@gmail.com}
\affiliation{Center for Applied Mathematics and Theoretical Physics,
University of Maribor, Mladinska 3, SI-2000 Maribor, Slovenia}

\begin{abstract} 
We analytically construct exact crystalline eigenstates of a piecewise-linear quantum map on the torus in both the mixed and fully chaotic regimes. The admissible Hilbert-space dimensions are governed by arithmetic constraints arising from classical lattice invariance and additional quantum phase-matching conditions. Their existence depends on the choice of quantization, particularly on the boundary twists and relative branch phases. In the mixed regime, the coexistence of arithmetic invariant lattices and distinct dynamical invariant components raises the question of semiclassical eigenstate separation. We show that resonant interference between global crystalline eigenstates and island-supported states suppresses the Husimi weight within the regular island while preserving crystalline order in the chaotic component. In the fully chaotic regime, crystalline eigenstates exhibit semiclassical equidistribution, with entropy localization lengths well above the random state prediction. These findings connect crystalline eigenstates with the arithmetic properties of classical invariant lattices, quantum phase compatibility, and semiclassical eigenstate separation beyond globally linear maps.
\end{abstract}
\maketitle

\section{Introduction}
The connection between classical dynamics and the structure of quantum eigenstates, alongside its connection to spectral statistics, constitutes a fundamental problem in quantum chaos \cite{gutzwiller2013chaos,haake2019quantum,stockmann2007quantum,berry2017half}, providing fertile ground for recent developments in many-body quantum chaos. While the latter has deep implications for number theory, notably through the Hilbert--P\'olya conjecture, which relates the nontrivial zeros of the Riemann zeta function to the spectrum of a hypothetical self-adjoint operator \cite{berry1999riemann}, the former has motivated several fundamental conjectures and results concerning the semiclassical structure of quantum eigenstates. For systems with a mixed phase space, Percival's conjecture \cite{Percival1973} predicts the semiclassical separation of almost all eigenstates into regular and irregular classes, whose phase-space representations are expected to condense uniformly on the corresponding classical invariant components, according to the principle of uniform semiclassical condensation (PUSC) \cite{robnik1998topics}. For classically ergodic systems, the quantum ergodicity theorem establishes the semiclassical equidistribution of almost all eigenstates, while the quantum unique ergodicity conjecture addresses the absence of exceptional subsequences in certain classically chaotic systems \cite{RudnickSarnak1994}. At the level of local fluctuations, Berry's random wave conjecture further suggests that typical chaotic eigenfunctions can be locally described by Gaussian random superpositions of plane waves \cite{Berry1977}. Nevertheless, classical chaos does not necessarily imply randomness at the level of individual quantum eigenstates, as exemplified by quantum scars \cite{Heller1984} and arithmetic quantum chaos \cite{Keating1991,Bogomolny1992,Bogomolny1997}.

Quantum maps on the torus provide natural minimal models for investigating these issues, owing to their finite-dimensional Hilbert spaces and the simplicity of their quantization. A prominent example is the quantum cat map, introduced by Hannay and Berry \cite{HannayBerry1980}, in which the arithmetic properties of the underlying fully chaotic linear dynamics give rise to exceptional quantum features. In particular, Nonnenmacher \cite{nonnenmacher1997crystal} established a connection between classical invariant lattices and the crystalline patterns formed by the Husimi zeros of certain quantum eigenstates. Such crystalline eigenstates exhibit microscopic phase-space order that is substantially different from the statistical structures expected for typical chaotic eigenstates. A natural question is whether such exact crystalline structures are restricted to globally linear maps or can also emerge in systems with more complex classical dynamics.

Piecewise-linear maps offer a natural setting for addressing this question. While retaining the analytical simplicity of linear dynamics within individual branches, their global dynamics can exhibit rich phase-space structures, including the coexistence of regular islands and chaotic seas \cite{wojtkowski1981model}. More specifically, we are interested in the coexistence of arithmetic invariant lattices and distinct dynamical invariant components in mixed phase space. While the former can give rise to global crystalline eigenstates, the latter underlie the semiclassical separation of regular and irregular eigenstates predicted by Percival's conjecture. The central question is then how these two types of classical invariant structures manifest themselves at the quantum level, in particular, how arithmetic structures affect semiclassical eigenstate separation.

The existence of crystalline eigenstates also depends on the choice of quantization. Different quantizations of the same classical map can exhibit distinct quantum properties, as illustrated by studies of the quantum baker map, a paradigmatic piecewise-linear map \cite{BalazsVoros1989,Saraceno1990,patoary2026discrete}, and more recently, by investigations of spectral anomalies and broken symmetries in this map \cite{ShouSciPost}. For piecewise-linear maps on the torus, in addition to the boundary twists associated with the quasiperiodic boundary conditions, relative phases between individual branches can be introduced through additive constants in the piecewise-defined kicking potential. These phases leave the classical force unchanged within each branch but can affect quantum interference between different branches, providing an additional degree of freedom in quantization that is absent in globally linear maps.

In this work, we investigate the crystalline eigenstates of a piecewise-linear quantum map on the torus in both the mixed and fully chaotic regimes. In Sec.~\ref{sec:classical}, we introduce the classical map, discuss its dynamical properties, and establish the arithmetic conditions for its invariant lattices. In Sec.~\ref{sec:quantization}, we present the torus quantization, including boundary twists and relative branch phases, and discuss the classical and quantum symmetries. The Husimi representation is introduced in Sec.~\ref{sec:husimi} and  we investigate in Sec.~\ref{sec:resonant} the resonant states associated with the regular island. In Sec.~\ref{sec:crystalline-outside-island}, we analytically construct exact crystalline eigenstates based on classical invariant lattices and establish the additional quantum phase-matching conditions governing their existence. We further investigate the interplay between crystalline combs and island-supported states in the mixed regime, showing how resonant interference suppresses the Husimi weight within the island while preserving crystalline order in the chaotic component. In Sec.~\ref{sec:full}, we characterize the phase-space localization properties of crystalline eigenstates in the fully chaotic regime and their deviations from random state predictions. Finally, Sec.~\ref{sec:summary} summarizes our results.

\section{Classical properties of the piecewise-linear map}
\label{sec:classical}
We consider area-preserving, discrete-time classical maps $\Omega$ on a phase-space with the topology of a two-dimensional torus $\mathbb{T}^2$, given by the form
\begin{equation}
    \begin{aligned}
        p_{n+1}&=p_n+kf(x_n) \quad (\text{mod}\ 1),\\
        x_{n+1}&=x_n+p_{n+1}\quad (\text{mod}\ 1),
    \end{aligned}
\end{equation}
where $k$ acts as a control parameter that determines the transition from regular to chaotic (ergodic) dynamics of the map. When $f(x_n)=\sin(2\pi x_n)$, the system is the standard map, a prototype model widely used to study the hierarchical structure of KAM islands and cantori. We consider a map:
\begin{align}
    f(x_n) = 
\begin{cases}
    x_n & \text{if } 0 \leq x_n < \frac{1}{4}, \\
    \frac{1}{2} - x_n & \text{if } \frac{1}{4} \leq x_n < \frac{3}{4}, \\
    x_n-1 & \text{if } \frac{3}{4} \leq x_n \leq 1.
\end{cases}
\end{align}
This map can be regarded as a piecewise-linear approximation to the standard map, hereafter referred to as the piecewise-linear standard map \cite{scharf1992quantum}, in which the sinusoidal kicking force is approximated by the piecewise-linear function $f(x_n)$.

\subsection{Stability and the disappearance of regular islands}
The tangent dynamics is governed by the Jacobian
\label{sec:classical-1}
\begin{equation}
J(x)=
\begin{pmatrix}
1+kf'(x) & 1\\
kf'(x) & 1
\end{pmatrix},
\quad \det J(x)=1.
\end{equation}
Since the force is piecewise linear, the Jacobian is
constant within each branch and can be written uniformly as
\begin{equation}
\label{eq:jacobi}
    J_\sigma=
    \begin{pmatrix}
        1+\sigma k&1\\
        \sigma k&1
    \end{pmatrix},
    \quad
    J_{\mathrm c}=J_{-1},
    \quad
    J_{\mathrm o}=J_{+1}.
\end{equation}
Here $\sigma=-1$ labels the central branch,
$1/4<x<3/4$, and $\sigma=+1$ labels the two outer
branches. Their traces are
\begin{equation}
    \operatorname{tr}J_{\mathrm c}=2-k,
    \quad
    \operatorname{tr}J_{\mathrm o}=2+k.
\end{equation}
For a matrix with unit determinant,
$|\operatorname{tr}J|<2$ characterizes elliptic linear
stability, while $|\operatorname{tr}J|>2$ characterizes
hyperbolic instability. Thus, for $0<k<4$, the central
branch is locally elliptic and the outer branches are
hyperbolic. At $k=2$, the central Jacobian
satisfies $J_{\mathrm{c}}^4=I$, corresponding to
finite-order linear dynamics. Similarly, at \(k=3\), \(J_{\mathrm{c}}^3=I\), so the central linear dynamics has order three. These relations apply to trajectories that remain within the central branch. At $k=4$, the central branch becomes parabolic, with $\operatorname{tr}J_{\mathrm{c}}=-2$, and supports
a continuous one-parameter family of marginally unstable period-two orbits along $p=2x-1$, for $1/4<x<3/4$. This family occupies a set of zero measure in phase-space.

\begin{figure*}
    \centering
    \includegraphics[width=0.9\linewidth]{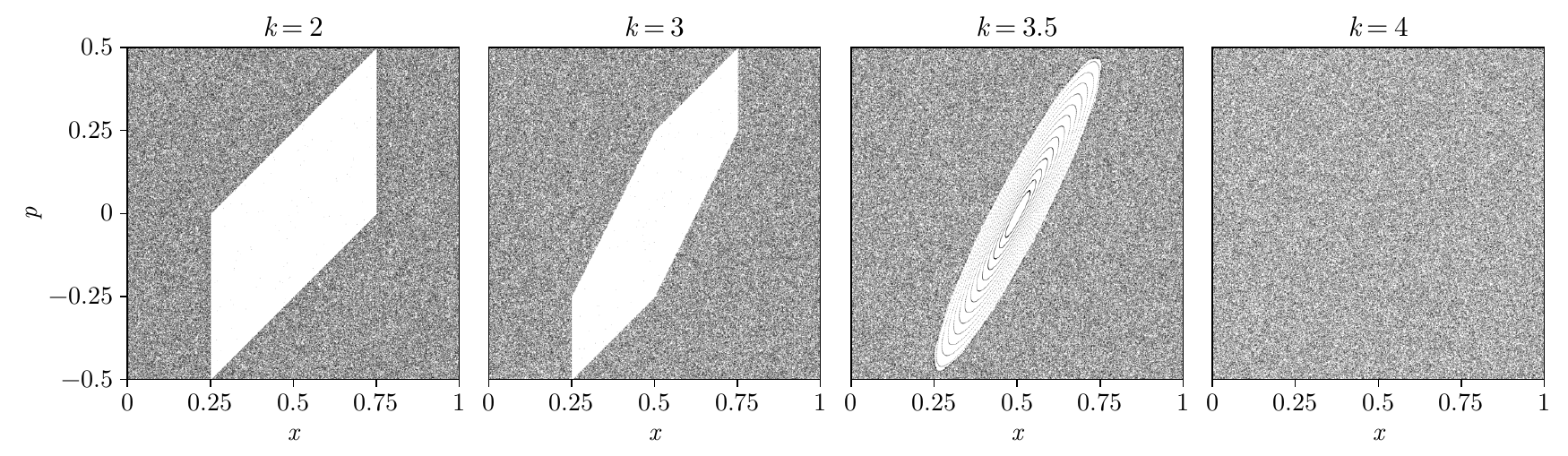}
    \caption{Poincaré sections of the piecewise-linear area-preserving map for  $k=2,3,3.5, 4$, the regular islands have sharply defined polygonal boundaries, forming a quadrilateral and a hexagon, respectively. At $k=3.5$, the regular island has an elliptical boundary, whereas at $k=4$ the elliptic island disappears and the central dynamics becomes parabolic. The phase-space is represented by $x\in[0,1)$ and $p\in[-1/2,1/2)$.}
    \label{fig:ps}
\end{figure*}

For this map, it has been proved that no stable
islands exist for $k\geq 4$, whereas for $0<k<4$
the phase-space contains an isolated regular island
\cite{wojtkowski1981model}. Its geometry is determined
by the rotation angle of the central Jacobian.
In particular, the island has an elliptic shape when
\begin{equation}
\frac{1}{\pi}\arccos\left(\frac{k}{2}-1\right)
\notin\mathbb{Q},
\end{equation}
whereas rational values correspond to polygonal
boundaries. For the special parameter sequence
\begin{equation}
k_n=2\left(1+\cos\frac{\pi}{n}\right),
\quad n=2,3,\ldots,
\end{equation} 
the regular island
takes the form of a $2n$-sided polygon. This polygonal structure can be understood from the
iterated boundaries of the central branch. Introducing
the shifted coordinate $y=x-1/2$ and
$\mathbf z=(y,p)^T$, the invariant regular region is
given by the intersection of the strips
\begin{equation}
    \left|
    \mathbf e_1^T J_{\mathrm c}^{\,t}\mathbf z
    \right|
    \leq \frac14,
    \quad t=0,\ldots,r-1,
\end{equation}
where $\mathbf e_1=(1,0)^T$ and
$r=\operatorname{ord}(J_{\mathrm c})$ denotes the
smallest positive integer satisfying
$J_{\mathrm c}^{\,r}=I$. For $k=k_n$, the central Jacobian $J_{\mathrm c}^{\,n}=I$ for odd $n$,
whereas $J_{\mathrm c}^{\,n}=-I$ for even $n$.
Consequently, the iterated constraints generate
$n$ distinct strips, whose intersection forms a
$2n$-sided polygon, as illustrated by the Poincar\'e sections in Fig.~\ref{fig:ps}.

More generally, the stability of a trajectory is
determined by the product of Jacobians along its orbit, $M_n=J(x_{n-1})\cdots J(x_1)J(x_0)$, with the finite-time Lyapunov exponent
\begin{equation}
\lambda_n=\frac{1}{n}\log\|M_n\|.
\end{equation}
Local ellipticity therefore does not necessarily imply
global regularity, since trajectories may cross different
branches of the map. The sharply defined boundaries of
the regular regions arise from the piecewise linear form of $f(x)$ and the resulting discontinuities in the Jacobian.
Their boundaries are formed by marginally unstable periodic orbits (MUPOs) or quasiperiodic trajectories, which can induce prolonged trapping and algebraic stickiness in the surrounding chaotic dynamics.

Another way of viewing this map is as the limit of a sequence of smooth maps, whose kicking forces \(f_M(x)\) are obtained by truncating the Taylor series expansion $f(x)= \lim_{M\to\infty}f_M(x)$, with
\begin{align}
\label{eq:map-smooth}
 f_M(x)& = \frac{1}{2\pi}\sum_{l=0}^M \frac{(2l-1)!!}{(2l)!!(2l+1)}\sin^{2l+1}(2\pi x).
\end{align}
For small values of \(M\) and $k<4$, the smoothing of \(f_M(x)\) induces tiny island chains around the main regular island, as expected from the KAM theorem. As \(M\) increases, these island chains generally become less visible as the border between regular and chaotic regions becomes sharper, in the limit \(M\to\infty\), they disappear. This occurs because the limiting potential from \(f(x)\) violates the smoothness assumptions of the KAM theorem in a minimal way: It is a \(C^1\), but not a \(C^2\) function of the coordinate, since $f(x)$ is \(C^0\). As a result, the phase-space can be sharply divided, meaning that regular and chaotic regions of positive measure are separated by non-hierarchical borders formed by simple curves, in contrast to the hierarchical structures commonly found in generic Hamiltonian systems.

\subsection{Classical invariant lattices}
\label{sec:classical-invariant-lattices}

Using the branch Jacobians $J_\sigma$ defined in
Eq.~\eqref{eq:jacobi}, the piecewise-linear map takes the form
\begin{align}
    \boldsymbol z'=\Omega(\boldsymbol z)
    =J_\sigma\boldsymbol z+\boldsymbol c_\sigma\pmod1,
\end{align}
where $\boldsymbol z=(x,p)^{\mathsf T}$. For integer $k$, the left and right outer offsets,
$\boldsymbol 0$ and $-k(1,1)^{\mathsf T}$, coincide
modulo the torus. The branch offsets are therefore
\begin{align}
    \boldsymbol c_+=\boldsymbol 0,
    \quad
    \boldsymbol c_-=\frac{k}{2}(1,1)^{\mathsf T}.
\end{align}
In this case, the branch matrices belong to
$SL(2,\mathbb Z)$, and their affine offsets are
rational modulo one. These arithmetic properties
motivate the study of finite invariant lattices
on the torus, represented as translates of finite
additive subgroups.

A finite additive subgroup $H\subset\mathbb T^2$ containing
$N_{\mathrm{cl}}$ points admits a Hermite representation \cite{cohen2013course}
\begin{align}
    H
    &=
    B\mathbb Z^2\pmod1,
    \quad
    B=
    \frac1{N_{\mathrm{cl}}}
    \begin{pmatrix}
        a&b\\
        0&d
    \end{pmatrix},
\end{align}
where $a,d $ are positive integers, $ad=N_{\mathrm{cl}}$ and $0\le b<a$. The columns of $B$ generate $H$, and $\det B=1/N_{\mathrm{cl}}$ is
its primitive cell area. An affine lattice is a
translate
\begin{align}
    \mathcal L=\boldsymbol t+H,
    \quad
    \boldsymbol t=(t_x,t_p)\in\mathbb T^2.
\end{align}

The subgroup \(H\) determines the lattice geometry, while \(\boldsymbol t\) is the classical lattice offset specifying its position on the torus. Each affine branch preserves the entire lattice precisely when
\begin{equation}
 \label{eq:branchwise-lattice-invariance}
     B^{-1}J_\sigma B
    \in SL(2,\mathbb Z),\quad 
    B^{-1}\big[(J_\sigma-I)\boldsymbol t+\boldsymbol c_\sigma\big]
    \in\mathbb Z^2.   
\end{equation}   
Here $SL(2,\mathbb Z)$ denotes the integer matrices with
determinant one, $I$ is the $2\times2$ identity matrix. The first condition preserves the
underlying subgroup $H$, while the second ensures
compatibility with its translation and the branch offset. 
These branchwise conditions are sufficient for
invariance under the full piecewise map.
For sufficiently large finite affine lattices,
they are also necessary, as stated in the
following proposition.

\noindent\textbf{Proposition.}
Let $k\in\mathbb Z$ and let
$\mathcal L=\boldsymbol t+H\subset\mathbb T^2$
be a finite affine lattice with
$N_{\mathrm{cl}}\gg1$. Then
\begin{equation}
\label{eq:full-branchwise-equivalence}
    \Omega(\mathcal L)=\mathcal L
    \quad\Longleftrightarrow\quad
    J_\sigma\mathcal L+\boldsymbol c_\sigma
    =\mathcal L,\quad \sigma=\pm1.
\end{equation}
The proof is given in Appendix~\ref{app1}.
Thus, in the large lattice regime,
full map invariance is equivalent to
simultaneous branchwise invariance.

To derive the arithmetic restrictions, the same lattice can be described through its position columns. The position coordinates generated by \(B\) have spacing \(\gcd(a,b)/N_{\mathrm{cl}}\). Setting
\begin{align}
\label{eq:pos}
  v=\gcd(a,b),
\quad
\ell={N_{\mathrm{cl}}}/{v}  
\end{align}
therefore gives \(\ell\) position columns, each containing \(v\) equally spaced momentum points. Consequently, $N_{\mathrm{cl}}=ad=\ell v$.
For an invariant affine lattice, the positions before and after one iteration satisfy \(t_x+\ell^{-1}\mathbb Z/\mathbb Z\). Hence
\begin{align}
\label{eq:momenta-lattice}
  p'=x'-x\in\frac1\ell\mathbb Z/\mathbb Z.  
\end{align}
Because the invertible map permutes the lattice points, every
momentum coordinate appears as $p'$ after one iteration.
All momenta thus lie on this grid.
In particular, the spacing $1/v$ within a column must
be an integer multiple of $1/\ell$, implying $
\ell=\eta v$, where $\eta$ is an integer. 

\begin{figure}
    \centering
    \includegraphics[width=\linewidth]{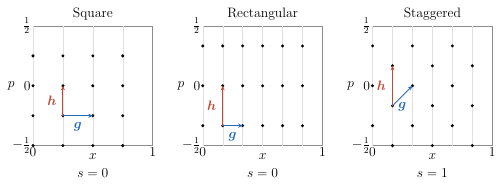}
    \caption{
    Representative square, rectangular, and staggered
    lattice geometries in the column description.
    The generators $\boldsymbol g$ and $\boldsymbol h$
    connect adjacent position columns and successive
    momentum points within a column.}
    \label{fig:lattice-generators}
\end{figure}

The same subgroup $H$ can therefore be written as
\begin{align}
    H=B\mathbb Z^2
    =\operatorname{span}_{\mathbb Z}
    \{\boldsymbol g,\boldsymbol h\}\pmod1,
\end{align}
with generators
\begin{align}
\label{eq:column-generators}
    \boldsymbol g=\frac1\ell
    \begin{pmatrix}1\\s\end{pmatrix},
    \ \boldsymbol h=
    \begin{pmatrix}0\\1/v\end{pmatrix},
    \ s=0,\ldots,\eta-1.
\end{align}
The vector $\boldsymbol g$ connects adjacent position columns,
with momentum displacement $s/\ell$, while
$\boldsymbol h$ connects adjacent momentum points within
a column. Adding \(\boldsymbol h\) to \(\boldsymbol g\) changes \(s\) by \(\ell/v=\eta\), so \(s\) is defined modulo \(\eta\). Fig.~\ref{fig:lattice-generators} illustrates this
description. For $s=0$, adjacent columns are aligned,
giving a rectangular lattice, with a square lattice
when $\ell=v$. Nonzero $s$ allows displaced columns
and hence oblique or staggered geometries.

Preservation of $H$ by the center and outer linear branches, expressed by
the first condition in
Eq.~\eqref{eq:branchwise-lattice-invariance}, can be
checked directly on the generators:
\begin{subequations}
\begin{align}
    J_\sigma\boldsymbol h
    &=
    \eta\boldsymbol g+(1-s)\boldsymbol h,
    \\
    J_\sigma\boldsymbol g
    &=
    (1+\sigma k+s)\boldsymbol g
    +\frac{\sigma k(1-s)-s^2}{\eta}\boldsymbol h.
\end{align}
\end{subequations}
The first expression always has integer coefficients.
In the second, requiring the coefficient of
$\boldsymbol h$ to be an integer gives
\begin{align}
\label{eq:lattice-congruences}
    s^2+\sigma k(s-1)\equiv0\pmod\eta,
    \quad \sigma=\pm1.
\end{align}
Adding and subtracting these conditions yields
\begin{equation}
2s^2\equiv0\pmod\eta,
    \quad
    2k(s-1)\equiv0\pmod\eta.
\end{equation}
The identity $s^2-(s-1)(s+1)=1$ then implies
$\eta\mid2k$.
Moreover, even $\eta$ requires even $k$, since odd $k$
would give $s^2+s+1\equiv0\pmod2$, which has no solution. The lattice size is \(N_{\mathrm{cl}}=\eta v^2\), with \(\eta\mid2k\). The generator congruences further restrict the allowed column displacements \(s\).

The second condition in
Eq.~\eqref{eq:branchwise-lattice-invariance}
imposes an additional parity restriction.
The momentum-grid condition in
Eq.~\eqref{eq:momenta-lattice}, applied to
$\boldsymbol t\in\mathcal L$, gives
$\ell t_p\in\mathbb Z$.
The position component of
$(J_\sigma-I)\boldsymbol t+\boldsymbol c_\sigma$
must be an integer multiple of $1/\ell$ modulo one,
giving
\begin{align}
    \ell(kt_x+t_p)\in\mathbb Z,
    \quad
    \ell(-kt_x+t_p+k/2)\in\mathbb Z.
\end{align}
Adding these conditions and using
$\ell t_p\in\mathbb Z$ yields $\ell k/2\in\mathbb Z$.
For odd $k$, $\ell$ must therefore be even.
Eq.~\eqref{eq:lattice-congruences} requires $\eta$
to be odd in this case, so $\ell=\eta v$ implies that
$v$ is even. 

The resulting necessary arithmetic restrictions for
a classical invariant lattice are therefore
\begin{align}
\label{eq:classical-lattice-arithmetic}
    N_{\mathrm{cl}}=\eta v^2,
    \quad
    \eta\mid2k,
    \quad
    kv\ \text{even},
\end{align}
where $\eta$ and $v$ are positive integers.
For each pair $(\eta,v)$, the admissible geometries
defined by Eq.~\eqref{eq:column-generators} are obtained by selecting the values $s=0,\ldots,\eta-1$ that satisfy Eq.~\eqref{eq:lattice-congruences}. Unlike the regular islands, these discrete invariant structures are not associated with elliptic stability and can persist after the regular islands disappear.

For \(k=2\), the generator conditions permit \((\eta,s)=(1,0)\) and \((2,0)\), giving square and \(2{:}1\) rectangular lattices, without parity restriction for \(v\). For \(k=3\), the admissible pairs are \((\eta,s)=(1,0)\) and \((3,0)\), giving square and rectangular lattices \(3{:}1\), with \(v\) even. 
Writing \(v=m\) for \(k=2\) and \(v=2m\) for \(k=3\), the classical lattice families become
\begin{align}
\label{eq:classical-arith}
\begin{aligned}
k=2:\quad &N_{\mathrm{cl}}=m^2,\;2m^2,\\
k=3:\quad &N_{\mathrm{cl}}=4m^2,\;12m^2,
\end{aligned}
\quad m=1,2,\ldots.  
\end{align}

\section{Quantization of the piecewise-linear map}
\label{sec:quantization}

\subsection{Canonical quantization on the torus}
We quantize the classical map on the unit torus
$\mathbb{T}^2=[0,1)\times[0,1)$, with the effective
Planck constant satisfying $2\pi\hbar={1}/{N}$, where $N$ denotes the dimension of the quantum
Hilbert space. The torus quantization is characterized by two
Bloch phases (boundary twists), $\boldsymbol{\theta}=(\theta_x,\theta_p)$,
which specify the quasiperiodic boundary conditions
in the position and momentum representations, respectively. Under translations by one period in either representation, quantum states are periodic up to the corresponding phase factors
\begin{equation}
\psi(x+1) = e^{2\pi i\theta_x}\psi(x),\quad
   \tilde{\psi}(p+1) = e^{-2\pi i\theta_p}\tilde{\psi}(p).
\label{eq:torus_boundary_conditions}
\end{equation}
These conditions determine the corresponding discrete
position and momentum coordinates, 
\begin{align}
    x_j=\frac{j+\theta_p}{N},\quad p_m=\frac{m+\theta_x}{N},
\end{align}
with $j,m=0,\ldots,N-1$, and the periodic boundary conditions correspond to $\theta_x=\theta_p=0$. 

The classical map admits a generating function
\begin{equation}
    S(x',x)
    =\frac{1}{2}(x'-x)^2+kh(x),
    \label{eq:generating_function}
\end{equation}
where $h'(x)=f(x)$, $x$ and $x'$ denote the position coordinates before and after the map. The classical map is recovered through the canonical
relations $p=-{\partial S}/{\partial x}$, $p'={\partial S}/{\partial x'}$. 
In the semiclassical approximation, the position-space
propagator associated with a canonical transformation
takes the form
\begin{equation}
    U(x',x)\simeq
    \frac{1}{\sqrt{2\pi i\hbar}}
    \left|
    \frac{\partial^2 S(x',x)}
    {\partial x'\partial x}
    \right|^{1/2}
    \exp\big[\frac{i}{\hbar}S(x',x)\big],
    \label{eq:semiclassical_kernel}
\end{equation}
where the phase is determined by the classical action
and the prefactor accounts for the local stability of
the canonical transformation. 

The Bloch phases are not entirely independent.
For the free shear \((x,p)\mapsto(x+p,p)\) generated by
$S_T(x',x)=(x'-x)^2/2$, the momentum-space
propagation phase is
$a(p)=\exp[-ip^2/(2\hbar)]$.
Since $p_{m+N}=p_m+1$, we have
\begin{equation}
    {a(p_{m+N})}/{a(p_m)}
    =(-1)^N e^{-2\pi i\theta_x}.
\end{equation}
Preservation of a fixed Bloch sector therefore requires 
\begin{align}
\label{eq:phase-x}
  \theta_x=N/2\pmod{1},  
\end{align}
while $\theta_p$ remains arbitrary. Define the finite-dimensional
quantum propagator by evaluating the generating
function on the discrete position grid,
\begin{equation}
    [U_N^G(\theta_p)]_{j'j}
    =
    \frac{e^{-i\pi/4}}{\sqrt N}
    \exp\left[
        2\pi iN S(x_{j'},x_j)
    \right].
    \label{eq:quantum_map}
\end{equation}

The same quantum map can alternatively be obtained
from the Floquet quantization of the corresponding
kicked Hamiltonian. The one-period evolution operator
is given by
\begin{equation}
    U_N^{\mathrm F}
    =
    \exp\big(-\frac{i\hat p^2}{2\hbar}\big)
    \exp\big(\frac{ik h(\hat{x})}{\hbar}\big).
\end{equation}
Introducing the generalized discrete Fourier transform
\begin{equation}
    (F_N^{\boldsymbol{\theta}})_{mj}
    =
    \frac{1}{\sqrt N}
    \exp\big[
        -\frac{2\pi i}{N}
        (m+\theta_x)(j+\theta_p)
    \big],
\end{equation}
the Floquet operator takes the form
\begin{equation}
    U_N^{\mathrm F}(\boldsymbol{\theta})
    =
    (F_N^{\boldsymbol{\theta}})^\dagger
    D_T(\theta_x)
    F_N^{\boldsymbol{\theta}}
    D_K(\theta_p),
    \label{eq:floquet_matrix}
\end{equation}
where
\begin{subequations}
   \begin{align}
    [D_T(\theta_x)]_{mm}
    &=\exp\big[
        -\frac{\pi i}{N}(m+\theta_x)^2
    \big],\\
    [D_K(\theta_p)]_{jj}
    &=\exp\left[
        2\pi iNk h(x_j)
    \right].
\end{align} 
\end{subequations}
For $\theta_x=N/2\pmod 1$, the quadratic
Gauss-sum identity yields $U_N^{\mathrm F}(\theta_x,\theta_p)= U_N^G(\theta_p)$. Thus, the generating-function and Floquet
quantization are equivalent. The finite-dimensional Floquet matrix in Eq.~\eqref{eq:floquet_matrix} can nevertheless be defined for arbitrary boundary phases,
providing a more general family of unitary matrices.

For the piecewise-linear map, the potential $h(x)$ is obtained by
integrating the piecewise linear force $f(x)=h'(x)$ on each branch.
The continuous and periodic choice
\begin{equation}
h_0(x)=
\begin{cases}
\displaystyle \frac{x^2}{2},
& x\in I_1=[0,\tfrac14),\\[2mm]
\displaystyle -\frac{x^2}{2}+\frac{x}{2}-\frac{1}{16},
& x\in I_2=[\tfrac14,\tfrac34),\\[2mm]
\displaystyle \frac{x^2}{2}-x+\frac12,
& x\in I_3=[\tfrac34,1),
\end{cases}
\end{equation}
is referred to as the reference potential. Integrating the force separately on each branch leaves an arbitrary
additive constant $c_r$, giving the phase-variant potential
\begin{equation}
    h(x)=h_0(x)+c_r,\quad x\in I_r,\quad r=1,2,3.
\end{equation}
Within each branch, the constant $c_r$ leaves the classical force
unchanged and adds a phase $\alpha_r=2\pi Nk c_r\pmod{2\pi}$ to
the quantum kick. These branch dependent phases modify quantum
interference without changing the classical dynamics away from
the branch boundaries. The Floquet operator in
Eq.~\eqref{eq:floquet_matrix} therefore generalizes to
\begin{equation}
    U_N^{\mathrm F}(\boldsymbol{\theta},\boldsymbol{\alpha})
    =
    (F_N^{\boldsymbol{\theta}})^\dagger
    D_T(\theta_x)
    F_N^{\boldsymbol{\theta}}
    D_K(\theta_p)
    D_{\boldsymbol{\alpha}},
    \label{eq:floquet_phase_variant}
\end{equation}
where $D_K(\theta_p)$ is evaluated using the reference potential
$h_0(x)$, and
\begin{equation}
    D_{\boldsymbol{\alpha}}
    =\sum_{r=1}^{3} e^{i\alpha_r}P_r,
    \quad
    P_r=\sum_{j:\,x_j\in I_r}|x_j\rangle\langle x_j|.
\end{equation}
Here $P_r$ projects onto the discrete position states on branch $I_r$.

\subsection{Classical symmetries and the operator symmetries}
\label{sec:symmetries}

The classical map $\Omega$ possesses both reflection
symmetry and time-reversal symmetry. Since
$f(1-x)=-f(x)$, the reflection
\begin{equation}
    R(x,p)=(1-x,-p)
\end{equation}
satisfies
\begin{equation}
    R^2=I,
    \quad
    R\circ\Omega=\Omega\circ R,
\end{equation}
with coordinates understood modulo one.
Reflection exchanges the two outer branches and
maps the central branch onto itself. To express time reversal in the chosen ordering
of the kick and free propagation, define
\begin{equation}
    T_k(x,p)=(x,-p-kf(x)).
\end{equation}
This transformation is an anticanonical involution (it reverses the symplectic form, while preserving area magnitude)
satisfying
\begin{equation}
    T_k^2=I,
    \quad
    T_k\circ\Omega\circ T_k=\Omega^{-1}.
\end{equation}

The quantum realization of these symmetries depends
on the boundary conditions and branch phases.
Reflection maps
$\mathcal H_N(\boldsymbol{\theta})$ to
$\mathcal H_N(-\boldsymbol{\theta})$ and can act
within a fixed Bloch sector only when
\begin{equation}
    2\theta_x=2\theta_p=0\pmod 1.
\end{equation}
For the admissible free-shear sectors,
$\theta_x=N/2\pmod 1$, this restricts
$\theta_p$ to $0$ or $1/2$. The continuous reference potential satisfies
$h_0(1-x)=h_0(x)$. Consequently, in a
 Bloch sector compatible with reflections, its
quantization preserves the corresponding unitary
reflection operator $\widehat R$.
For the phase variants, reflection additionally
requires
\begin{equation}
    \alpha_1=\alpha_3\pmod{2\pi},
\end{equation}
while $\alpha_2$ remains unrestricted.
Provided that the assignment of grid points at
branch boundaries also respects reflection,
\begin{equation}
    [U_N^{\mathrm F},\widehat R]=0,
\end{equation}
and the spectrum separates into even and odd
reflection sectors. Unequal outer-branch phases
generally break this quantum symmetry.

Time reversal has a different dependence on the
branch phases. Write
\begin{equation}
    U_N^{\mathrm F}=AB,
    \quad A=(F_N^{\boldsymbol{\theta}})^\dagger
      D_T F_N^{\boldsymbol{\theta}},
    \quad B=D_KD_{\boldsymbol{\alpha}}.
\end{equation}
For $\theta_x=N/2\pmod 1$, the free-propagation
matrix is symmetric, $A^T=A$, while $B$ is
diagonal and unitary. If $\mathcal C$ denotes
complex conjugation of position-basis
coefficients, then
\begin{equation}
    \mathcal C A\mathcal C=A^{-1},
    \quad
    \mathcal C B\mathcal C=B^{-1}.
\end{equation}
The antiunitary operator $\widehat T=B^{-1}\mathcal C$ therefore satisfies
\begin{equation}
    \widehat T^2=I,
    \quad
    \widehat T U_N^{\mathrm F}\widehat T^{-1}
    =(U_N^{\mathrm F})^{-1}.
\end{equation}

For reference quantization without branch phases, this antiunitary symmetry is the quantum counterpart of $T_k$. Arbitrary branch phases modify its realization but preserve the symmetry relation. Unlike reflection symmetry, time-reversal symmetry requires neither $\alpha_1=\alpha_3$ nor $\theta_p\in{0,1/2}$, subject to the boundary-phase compatibility condition stated above. Branch phases can therefore break quantum reflection symmetry while preserving time-reversal symmetry, allowing the reflection sector decomposition to be removed without changing the antiunitary symmetry class. This distinction
is important for interpreting spectral statistics, which
must be evaluated within the appropriate symmetry sectors.

The classical-quantum correspondence does not uniquely determine how classical symmetries manifest themselves in quantum spectral correlations. A recent study of the baker map \cite{ShouSciPost}, a paradigm of classical chaos that is piecewise-linear yet has the same Jacobian on every branch, showed that different quantizations can exhibit distinct spectral signatures. In \emph{weak spectral anomalies}, short-range spectral statistics fail to reflect the classical reflection symmetry, whose signature persists in the early-time spectral form factor. In \emph{strong spectral anomalies}, quantization-dependent phases alter even this long-range signature by modifying interference between symmetry-related periodic orbits, without changing the leading classical dynamics. In the present map, branch-dependent phases likewise modify quantum reflection symmetry without changing the classical map. We focus below on their implications for eigenstate structure rather than spectral statistics.

\section{Husimi functions}
\label{sec:husimi}
The phases $\bm{\theta}=(\theta_x,\theta_p)\in[0,1)^2$
label a family of Hilbert spaces $\mathcal{H}_N(\bm{\theta})$. A state $|\psi\rangle\in\mathcal{H}_N(\bm{\theta})$
admits a position representation as a quasiperiodic sum,
\begin{align}
\label{eq:torus-state}
    \psi(x)
    =\sum_{\nu\in\mathbb{Z}}\sum_{j=0}^{N-1}
    e^{2\pi i\nu\theta_x}\psi_j
    \delta(x-x_j-\nu),
\end{align}
where $\psi_j=\langle x_j|\psi\rangle$. The states $|x_j\rangle$, localized
at $x=x_j\pmod 1$, form a complete orthonormal basis of
discrete position states. A coherent-state representation of
$\mathcal{H}_N(\bm{\theta})$ can be constructed from the
standard Weyl coherent states  $|\alpha\rangle_{\mathbb{R}}$ on the plane $\mathbb{R}^2$
\begin{align}
    |\alpha\rangle_{\mathbb{R}}
    =\exp\left[
   {(\alpha a^\dagger-\bar{\alpha}a)/\sqrt{\hbar}}
    \right]|0\rangle,
\end{align}
where $\alpha=(x+ip)/\sqrt{2}$ labels the center of the
wave packet. Their position wave functions are
\begin{equation}
\label{eq:kernel}
    {}_{\mathbb{R}}
    \langle x|\alpha\rangle =\frac{e^{-|\alpha|^2/2\hbar}}{(\pi\hbar)^{1/4}}\exp\{-[\frac{1}{2}(\alpha^2+x^2)-\sqrt{2}\alpha x]/\hbar\},    
\end{equation}
the subscript $\mathbb{R}$ here distinguishes the
 coherent states of the real-line from their counterparts on the torus.

Pairing Eq.~\eqref{eq:kernel} with the quasiperiodic
distribution in Eq.~\eqref{eq:torus-state} yields the
torus coherent-state amplitude
\begin{equation}
  \label{eq:coherent}
     {}_{\mathbb{R}}\langle \alpha|\psi\rangle
    =\int_{\mathbb{R}}dx\,
    {}_{\mathbb{R}}\langle\alpha|x\rangle\psi(x)
    =\sum_{j=0}^{N-1}
    {}_{\mathbb{T}}\langle \alpha|x_j\rangle\psi_j,  
\end{equation}
where
\begin{align}
    {}_{\mathbb{T}}\langle \alpha|x_j\rangle
    &=
    \sum_{\nu\in\mathbb{Z}}
    e^{2\pi i\nu\theta_x}
    {}_{\mathbb{R}}\langle\alpha|x_j+\nu\rangle.
\end{align}

Writing ${}_{\mathbb{T}}\langle\alpha|x_j\rangle
=(2N)^{1/4}\mathcal{E}$, the exact sum of $\mathcal{E}$ and its approximation are given by
\begin{align}
 \mathcal{E}
    &=\sum_{\nu\in\mathbb{Z}}
    e^{-\pi N(\nu+x_j-x)^2}
    e^{-i\pi Np(2x_j-x+2\nu)}
    e^{2\pi i\nu\theta_x}\nonumber\\
    &\simeq\mathcal{E}_0
    =
    e^{-\pi Nr^2}
    e^{-i\pi Np(x-2r)}
    e^{2\pi i(\Delta-r)\theta_x},
\end{align}
where $\Delta=x-x_j$ and the wrapped displacement
$r=\Delta-\lfloor\Delta+\tfrac12\rfloor$. The approximation retains the dominant Gaussian
term and has a uniformly exponentially small
absolute error as $N\to\infty$.
A detailed error estimate is given in
Appendix~\ref{app2}.

Diagonalizing the quantum propagator yields the quasienergies ${\phi_n}$ and the corresponding eigenstates
\begin{align}
 U_N|\psi_n\rangle=e^{i\phi_n}|\psi_n\rangle.   
\end{align}
Their phase-space structure is described by the Husimi function, obtained by projection onto a torus coherent state $|\alpha\rangle_{\mathbb{T}}$ centered at $(x,p)\in\mathbb{T}^2$,
\begin{equation}
   H_n(x,p)=\frac{1}{N}| {}_{\mathbb{T}}\langle\alpha|\psi_n\rangle|^2=\frac{1}{N}\big|\sum_{j=0}^{N-1}{}_{\mathbb{T}}\langle \alpha|x_j\rangle c_{nj} \big|^2,      
\end{equation}
where $c_{nj}\equiv\langle x_j|\psi_n\rangle$ denotes the expansion coefficient of $|\psi_n\rangle$ in the position basis. The prefactor \(1/N\) compensates for the normalization of the coherent states of the torus ${}_{\mathbb{T}}\langle\alpha|\alpha\rangle_{\mathbb T}\simeq N$, as proved in the Appendix~\ref{app2}, ensuring that \(0\le H_n(x,p)\le 1\). For every nonzero torus state $|\psi\rangle$, the Husimi function
has exactly $N$ zeros, counted with multiplicity. This follows
from the analytic structure and torus quasiperiodicity of the
coherent state overlap. We denote the Husimi zero set by
\begin{equation}
    \mathcal Z_\psi
    =\{\boldsymbol z=(x,p)\in\mathbb T^2:H_\psi(x,p)=0\}.
\end{equation}
When all zeros are simple, $\mathcal Z_\psi$ contains $N$ distinct points.

For each eigenstate one can compute the Wehrl entropy \cite{wehrl1979relation,lieb1978proof,gnutzmann2001renyi}
\begin{align}
    S_n= -N\int dxdp \ H_n(x,p)\ln H_n(x,p),
\end{align}
and for comparison, the mean Wehrl entropy of a random pure state is
\begin{align} 
    \langle S\rangle_N=\Psi(N+1)-\Psi(2)\sim \ln N+\gamma_e -1,
\end{align}
which equals the Shannon entropy of its expansion in a relatively random basis, where the expansion components are complex random numbers. Here, $\Psi(x)$ denotes the digamma function and $\gamma_e$ the Euler constant. Based on the Wehrl entropy, we define the entropy localization length as 
\begin{align}
  l_n={\exp(S_n)}/{N},
\end{align}
which serves as a measure of the phase-space localization of individual eigenstates. For random pure states, exponentiating the mean entropy yields $l_{\mathrm{RMT}}\simeq e^{\gamma_e-1}$ as $N\to\infty$.

The principle of uniform semiclassical condensation (PUSC), building on Percival's conjecture, provides a framework for relating these quantum distributions to the invariant structures of classical phase space.  In this picture, almost all eigenstates become concentrated on individual invariant components in the semiclassical limit. Regular eigenstates are associated with invariant structures inside regular regions, whereas chaotic eigenstates become equidistributed over their associated ergodic components. For chaotic eigenstates, $l_n\simeq\mu_{\mathrm c}l_{\mathrm{RMT}}$ is expected in the semiclassical limit, where $\mu_{\mathrm c}$ is the measure of the associated ergodic component. Husimi zeros provide complementary information: previous studies found that zeros of regular states tend to align along curves, whereas zeros of chaotic state spread throughout phase space, with asymptotic uniformity expected for generic fully chaotic systems.

At finite $\hbar$, eigenstates can exhibit structures associated with classical trajectories or transport barriers, including scars near unstable periodic orbits. Earlier studies of the present map identified structures associated with hyperbolic periodic orbits, homoclinic tangles, and separatrices. More recently, sticky eigenstates were identified near regular--chaotic boundaries formed by MUPOs or quasiperiodic trajectories \cite{yan2026sticky}. For MUPO boundaries, the fraction of sticky eigenstates decreases approximately as $\hbar^{1/2}$, a scaling linked to classical stickiness and algebraic recurrence statistics. This vanishing fraction is consistent with PUSC in the semiclassical limit.

\section{Resonant phases associated with the central island}
\label{sec:resonant}
PUSC describes where regular eigenstates concentrate, but does not determine their eigenphases. For the present map, further insight follows from the quadratic dynamics on the central branch. At $k=2$ and $k=3$, trajectories confined to this branch return to their initial phase-space points after four and three iterations, respectively, as shown in Sec.~\ref{sec:classical-1}. The corresponding auxiliary quantum dynamics yields a finite set of resonant phases that helps explain the clustering of regular eigenphases in the full spectrum.

This auxiliary model is obtained by extending the central quadratic potential to the real line. It describes resonances associated with states concentrated within the central island, without constituting an independent factor or an invariant block of the full quantum propagator. Introducing $y=x-\tfrac12$, the reference potential on the central branch becomes
\begin{align}
    h_0(x)
    =-\frac{x^2}{2}+\frac{x}{2}-\frac{1}{16}
    =\frac{1}{16}-\frac{y^2}{2}.
\end{align}
Its quadratic extension defines the auxiliary propagator
\begin{align}
\label{eq:central-quadratic-propagator}
    U_{\mathrm c}
    &=
    e^{-i\hat p^2/(2\hbar)}
    e^{ik(1/16-\hat y^2/2)/\hbar}
    \nonumber\\
    &=
    e^{ik/(16\hbar)}
    e^{-i\hat p^2/(2\hbar)}
    e^{-ik\hat y^2/(2\hbar)},
\end{align}
where $[\hat y,\hat p]=i\hbar$. The corresponding classical transformation is
\begin{align}
    \begin{pmatrix}y'\\p'\end{pmatrix}
    =
    J_{\mathrm c}
    \begin{pmatrix}y\\p\end{pmatrix},
\end{align}
where $J_c$ is given in Eq.~\eqref{eq:jacobi}. For $0<k<4$, this transformation is elliptic, with eigenvalues $e^{\pm i\beta_k}$, where
\begin{align}
\label{eq:central-rotation-angle}
    \cos\beta_k=1-\frac{k}{2},
    \quad 0<\beta_k<\pi.
\end{align}

Writing $s_k=\sin\beta_k$, the canonical coordinates
\begin{align}
\label{eq:transform-coord}
Q=\sqrt{s_k}y,
\quad
P={(p-\tfrac{k}{2}y)}/{\sqrt{s_k}},
\end{align}
bring the transformation into the rotation form 
\begin{align}
\begin{pmatrix}Q'\\P'\end{pmatrix}
=
\begin{pmatrix}
\cos\beta_k&\sin\beta_k\\
-\sin\beta_k&\cos\beta_k
\end{pmatrix}
\begin{pmatrix}Q\\P\end{pmatrix}.
\end{align}
In these  coordinates, the quadratic quantum evolution takes the form
\begin{equation}
   U_R=\exp\big[-i\beta_k(\hat n+\frac12)\big],
\quad
\hat n=\frac{\hat Q^2+\hat P^2}{2\hbar}-\frac12, 
\end{equation}
with its overall phase fixed by the reference propagator. Including the constant prefactor in Eq.~\eqref{eq:central-quadratic-propagator}, the auxiliary oscillator eigenstates satisfy
\begin{align}
\label{eq:fock-mode}
U_{\mathrm c}|n\rangle_{\mathrm c}
=e^{i\phi_n}|n\rangle_{\mathrm c},
\quad n=0,1,\ldots,
\end{align}
where
\begin{align}
\label{eq:resonant-phase}
\phi_n(k,N)
=
\frac{\pi Nk}{8}
-\beta_k(n+\frac12)
\pmod{2\pi}.
\end{align}
Here $\hbar=(2\pi N)^{-1}$ has been used. The first term arises from the constant part of the central potential, while the second is the oscillator rotation phase.

The connection to the full spectrum follows through island-localized quasimodes. An auxiliary mode concentrated well inside the central island is only weakly affected by the outer branches. Adapting this mode $|n\rangle_c$ to the discrete torus Hilbert space with the prescribed boundary conditions gives a candidate normalized quasimode $|\chi_{n,N}\rangle$. Its accuracy is measured by the residual $\varepsilon_{n,N}
=\left|
\left(U_N-e^{i\phi_n}\right)|\chi_{n,N}\rangle
\right|$,
which includes the effects of the outer branches and the torus boundary conditions. Since $U_N$ is unitary, the spectral theorem gives  $
    \min_{\lambda\in\operatorname{spec}(U_N)}
    \left|\lambda-e^{i\phi_n}\right|
    \leq\varepsilon_{n,N}$.
Thus, an accurate quasimode guaranties a full map eigenvalue close to the corresponding auxiliary phase. This relation explains why the quadratic model describes states deep inside the island more accurately than those approaching its boundary, without implying exact degeneracy throughout the regular spectrum.

When $\beta_k/(2\pi)$ is rational, the auxiliary phases are repeated periodically. At $k=2$, $\beta_2=\pi/2$, giving
\begin{align}
\label{eq:phase-k2}
   \phi_n(2,N)
    =
    \frac{\pi N}{4}
    -\frac{\pi}{2}(n+\frac12)
    \pmod{2\pi}.
\end{align}
For even $N$, they form the quartet $\{\pm\pi/4,\pm3\pi/4\}$, whereas for odd $N$ they form $\{0,\pm\pi/2,\pi\}$. 
At $k=3$, $\beta_3=2\pi/3$, giving
\begin{align}
\label{eq:phase-k3}
    \phi_n(3,N)
    =
    \frac{3\pi N}{8}
    -\frac{2\pi}{3}(n+\frac12)
    \pmod{2\pi}.
\end{align}
These auxiliary phases organize degenerate or nearly degenerate clusters of regular eigenstates in the full spectrum.

\begin{figure}[t]
    \centering
    \includegraphics[width=0.6\linewidth]{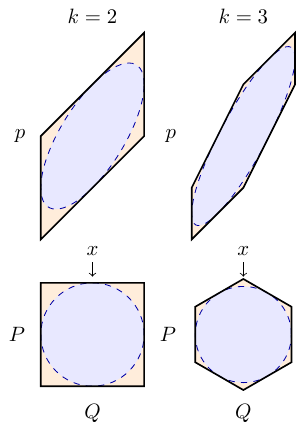}
    \caption{Regular islands in torus coordinates $(x,p)$ (top) and oscillator coordinates $(Q,P)$ (bottom).  The dashed ellipses map to the inscribed circles of the square ($k=2$) and hexagonal ($k=3$) islands.}
    \label{fig:companion-scheme}
\end{figure}

To estimate how many modes from a given class
fit inside the island, we use the island geometry in the
oscillator coordinates of Eq.~\eqref{eq:transform-coord}.
In the $(Q,P)$ plane, the classical orbit associated with
$|n\rangle_{\mathrm c}$ is a circle of radius
$\sqrt{2\hbar(n+\tfrac12)}$. It lies inside the inscribed-disk
of the island when 
\begin{equation}
  n+\tfrac12\leq \pi N R_{\mathrm{in}}^2,
  \label{eq:inscribed-disk-cutoff}
\end{equation}
where $R_{\mathrm{in}}$ is the island inradius and
$2\pi\hbar=1/N$. Applying this cutoff within each resonance
class gives a semiclassical count of the oscillator modes
whose classical orbits fit inside the island.

\section{Crystalline eigenstates outside the regular island}
\label{sec:crystalline-outside-island}
To characterize the phase-space support of states within the  spectral clusters, the island weight is defined as
\begin{align}
w_{\mathcal I,n}
=
N\int_{\mathcal I}H_n(x,p)dxdp,
\end{align}
where $\mathcal I$ denotes the central invariant island. The normalization $N\int_{\mathbb T^2}H_n(x,p)dxdp=1$ ensures $0\le w_{\mathcal I,n}\le1$. Values close to one indicate that the state lies mainly inside the island, whereas values close to zero indicate that it lies mainly outside. This measure distinguishes states with different phase-space support even when their eigenphases coincide. 
In previous work, we identified mixed or sticky eigenstates using an overlap index \cite{yan2024chaos,yan2024further,wang2023power}, defined here as
\begin{align}
w_n
&=
N\int_{\mathcal I}H_n(x,p)dxdp
-
N\int_{\mathbb T^2\setminus\mathcal I}H_n(x,p)dxdp\nonumber\\
&=2w_{\mathcal I,n}-1.
\end{align}
The two measures are therefore equivalent up to a linear rescaling.   Alongside resonant regular states with $w_{\mathcal I}\simeq 1$, we found in the map certain eigenphase clusters contain exceptional states with crystalline Husimi patterns lying mainly outside the central island. The occurrence of these states at selected Hilbert space dimensions suggests arithmetic constraints, beyond the central island resonance condition in Eq.~\eqref{eq:resonant-phase}.

\begin{figure}
    \centering
    \includegraphics[width=0.92\linewidth]{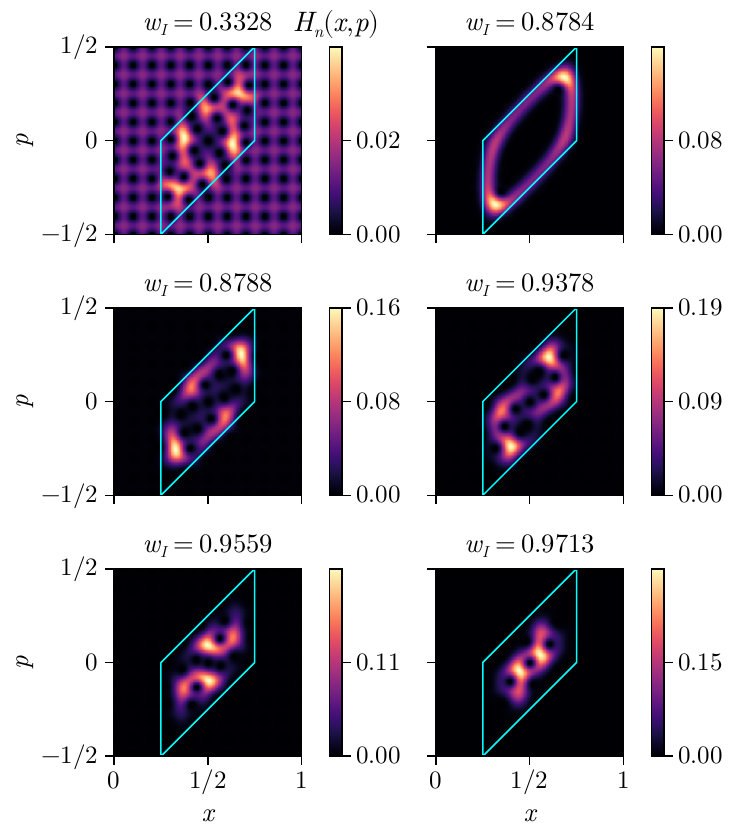}
    \caption{Husimi functions of the six states in the resonant cluster at $\phi=\pi/4$ for $k=2$ and $N=100$, taken directly from the Schur eigenbasis of $U_N$. States are ordered by increasing island weight, from left to right and top to bottom, with $w_{\mathcal I}$ indicated above each panel. Periodic boundary conditions and zero branch phases are used. Cyan lines mark the central invariant island.}
    \label{fig:cluster-raw}
\end{figure}

\begin{figure}
    \centering
    \includegraphics[width=0.92\linewidth]{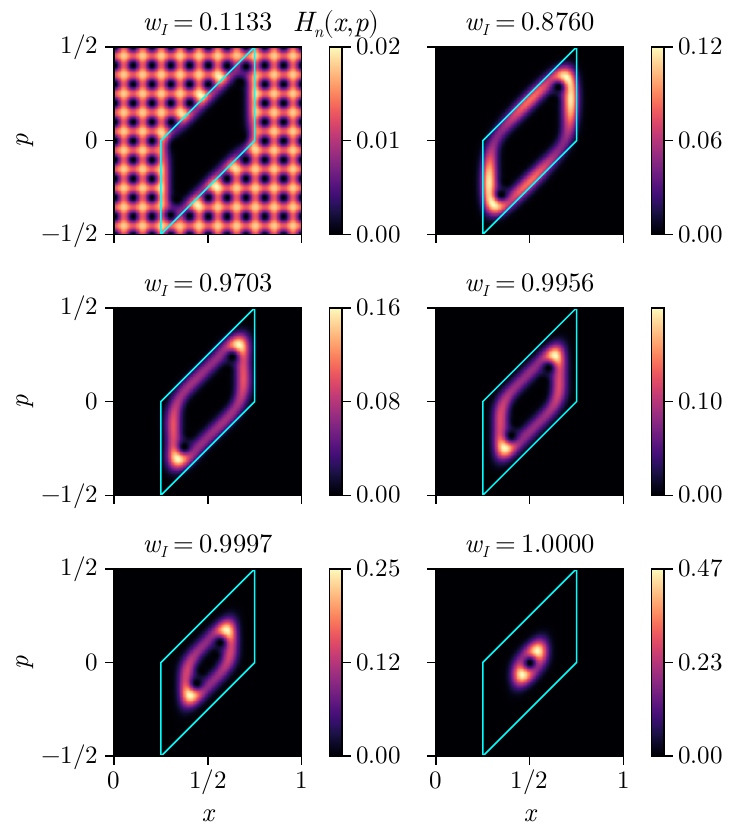}
    \caption{Husimi functions of the six island-resolved states obtained by diagonalizing the projected island-weight operator within the same eigenphase cluster as in Fig.~\ref{fig:cluster-raw}. States are ordered by increasing island weight, from left to right and top to bottom. The minimum-weight state in the first panel exhibits a crystalline pattern mainly outside the regular island, while the remaining states lie predominantly inside it.}
    \label{fig:cluster-island}
\end{figure}

Fig.~\ref{fig:cluster-raw} shows all six states in the eigenphase cluster at $\phi=\pi/4$ for $k=2$ and $N=100$ (hereafter referred to as a resonant cluster, since its eigenphase is the same as the resonant phase associated with the central island given by Eq.~\eqref{eq:resonant-phase}-\eqref{eq:phase-k3}), taken directly from the orthonormal Schur eigenbasis of $U_N$. A crystalline pattern is visible outside the island in the state with the smallest island weight, although this state also carries an appreciable island contribution. This coexistence requires care in interpretation: within the degenerate eigenspace, eigenvectors are not uniquely determined, and the basis returned by a numerical eigensolver can mix contributions with different phase-space support. For nearly degenerate eigenphases, the computed basis can also be sensitive to numerical errors when the splittings are unresolved. 

Exceptions to the eigenstate separation predicted by Percival's conjecture can occur near avoided crossings, where the corresponding eigenstates hybridize and carry appreciable weight in both regions. The fraction of such exceptional states is expected to vanish in the semiclassical limit. Ref.~\cite{hufnagel2002eigenstates} reported a systematic breakdown of this separation in spatially extended systems with transporting regular islands, arguing that it persists for all eigenstates in the semiclassical limit. In the compact phase space studied here, the raw Schur state raises a more specific question. Can a different basis within the same resonant cluster isolate the exterior crystalline pattern by suppressing the weight inside the regular island?

A physically motivated way to distinguish these contributions is to resolve the island weight within each cluster. Classically, the central island and the surrounding chaotic component are invariant regions with distinct dynamics. Their quantum phase-space weights are measured by the island-weight operator
\begin{equation}
    \label{eq:island-weight-operator}
    A_{\mathcal I}
    =\int_{\mathcal I}dx\,dp\,
    |\alpha\rangle_{\mathbb T}{}_{\mathbb T}\langle\alpha|,
    \quad
    \langle\psi|A_{\mathcal I}|\psi\rangle
    =w_{\mathcal I,\psi}.
\end{equation}
Let the columns of $W$ form an orthonormal basis of a selected resonant cluster. Diagonalizing the projected operator
\begin{align}
\label{eq:projected-island-weight}
    A_{\mathcal I}^{\mathrm{cl}}
    =W^\dagger A_{\mathcal I}W
\end{align}
gives an orthonormal basis that resolves the island weight within this subspace. Its smallest- and largest-eigenvalue states minimize and maximize the island weight among all normalized states in the cluster. For exact degeneracy, this change of basis preserves the eigenvalue equation. For a cluster with small eigenphase splittings, the rotated states are instead approximate eigenstates, whose accuracy is measured by their full propagator residuals. If the cluster eigenvalues satisfy $|\lambda_j-e^{i\phi}|\leq\varepsilon$, every normalized state $|\psi\rangle$ in its span satisfies $   \left\|\left(U_N-e^{i\phi}\right)|\psi\rangle\right\|
\leq\varepsilon$. The procedure therefore selects states with distinct phase-space support within a controlled spectral subspace, while allowing quantum coupling between the regular island and the chaotic component.

Fig.~\ref{fig:cluster-island} shows the resulting island-resolved states, with the minimum-weight state in the first panel. Compared with Fig.~\ref{fig:cluster-raw}, the reduced island contribution makes the square lattice pattern more evident in the chaotic component. The island-weight diagonalization selects this structure within the spectral cluster without changing the propagator. The remaining island weight quantifies the residual overlap with the regular region.

\begin{figure*}
    \centering
    \includegraphics[width=1.0\linewidth]{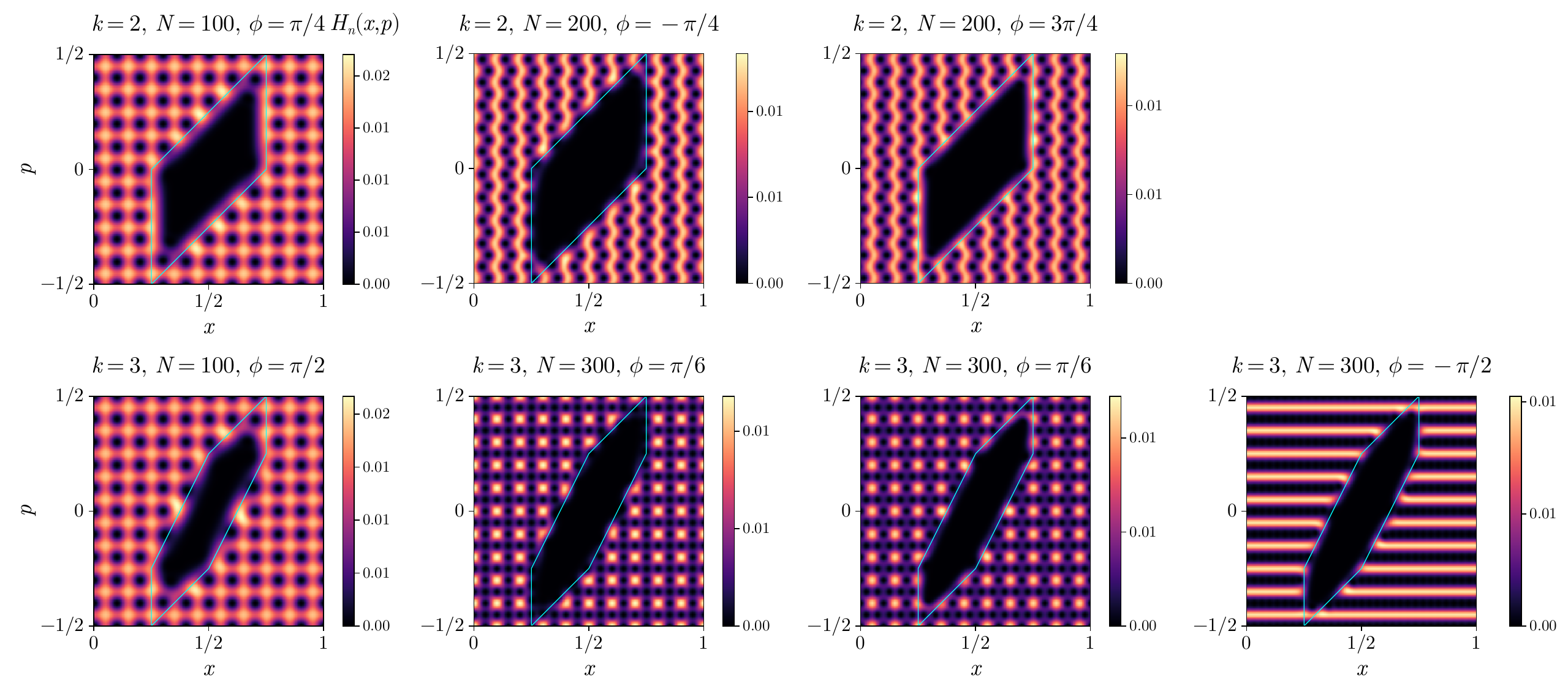}
    \caption{Husimi functions of island-resolved crystalline states at $k=2$ and $k=3$, with the Hilbert space dimension $N$ and eigenphase $\phi$ indicated above each panel. Crystalline patterns appear predominantly outside the central regular island. Periodic boundary conditions and zero branch phases are used.}
    \label{fig:all}
\end{figure*}

Crystalline states with strongly suppressed island weight also occur at other dimensions and at $k=3$, as illustrated in Fig.~\ref{fig:all}. The examples show similar and distinct lattice geometries, indicating that the phenomenon is not restricted to the square pattern in $k=2$ and $N=100$. More extensive numerical results reveal the arithmetic families
\begin{subequations}
\label{eq:quantum-arith}
\begin{align}
    k=2:\quad &N=m^2,\;2m^2,
    \quad m=2,4,6,\ldots,\\
    k=3:\quad &N=4m^2,\;12m^2,
    \quad m=1,3,5,\ldots.
\end{align}
\end{subequations}
These families satisfy the classical invariant lattice
conditions concluded in Eq.~\eqref{eq:classical-arith}, but exhibit additional parity restrictions on $m$. 

Classical invariant lattices thus provide candidate
geometries for crystalline eigenstates, as in quantum
cat maps \cite{nonnenmacher1997crystal}. However,
unlike the square lattice construction for cat maps,
where the classical and quantum arithmetic families
coincide, the present map requires additional quantum
conditions that restrict the allowed
Hilbert space dimensions. In the following, we connect classical invariant lattices to quantum translation sectors,
construct exact crystalline eigenstates from comb states, identify the additional arithmetic conditions for
their existence, and finally examine how resonant interference
suppresses the island weight while preserving crystalline
order in the chaotic component.

\subsection{From classical invariant lattices to quantum translation sectors}
\label{sec:quantum-translation-sectors}
For quantum cat maps, the exact Egorov property
relates the evolution of Weyl translations
directly to the underlying classical linear map.
For the present piecewise-linear map, such an exact
correspondence does not generally hold, since the
piecewise-quadratic kicking potential mixes Weyl
operators under quantum evolution. Consequently,
the compatibility of classical invariant lattices
with quantum translation structures must be
examined separately.

For a classical invariant lattice
$\mathcal L=\boldsymbol t+H$ discussed in Sec.~\ref{sec:classical-invariant-lattices}, the subgroup $H$
determines its translation geometry with $|H|=N_{\mathrm{cl}}=\eta v^2$. We consider
a subgroup
\begin{equation}
    L\subseteq H,\quad |L|=r,
\end{equation}
whose elements provide candidate phase-space
translations for quantum states. The choice
$L=H$ retains the full classical lattice geometry,
whereas a proper subgroup has a larger primitive
cell.

Let $\boldsymbol g_L=(g_{L,x},g_{L,p})^{\mathsf T}$ and
$\boldsymbol h_L=(h_{L,x},h_{L,p})^{\mathsf T}$ form a
positively oriented primitive basis of the planar lattice
whose reduction modulo is $L$. The subscripts $x$ and $p$
denote the position and momentum components. Their symplectic
product $\omega$ is the oriented area 
spanned by these vectors. Since the unit torus contains $r$
primitive cells, each has an area $1/r$, giving
\begin{align}
    \omega(\boldsymbol g_L,\boldsymbol h_L)
    =g_{L,x}h_{L,p}-g_{L,p}h_{L,x}=1/r.
\end{align}
A phase-space displacement
$\boldsymbol\lambda=(\lambda_x,\lambda_p)^{\mathsf T}$
is represented in the quantum Hilbert space
by a unitary Weyl translation operator
$\widehat T(\boldsymbol\lambda)$, which
implements the corresponding translation
in phase-space. These operators obey the
Weyl commutation relation determined by
the symplectic product of their displacement
vectors. 

For the lattice generators, the associated Weyl translations satisfy
\begin{align}
\label{eq:translation}
    \hat T(\boldsymbol g_L)\hat T(\boldsymbol h_L)
    =e^{-2\pi iN/r}
    \hat T(\boldsymbol h_L)\hat T(\boldsymbol g_L).
\end{align}
They commute when $r\mid N$, so that the primitive cell area $1/r$ is an integer multiple of the
Planck cell area $2\pi\hbar=1/N$. Their common eigenspaces,
referred to as quantum translation sectors, have dimension
\begin{align}
\label{eq:translation-sector-dimension}
    d_L=N/r.
\end{align}
However, their invariance under the Floquet propagator
 is not guaranteed by classical lattice
invariance and must be established separately.

Within a fixed quantum translation sector, every state acquires the same prescribed phases under the generating translations, leaving the Husimi function invariant:
\begin{align}
    H_\psi(\boldsymbol z+\boldsymbol\lambda)
    =H_\psi(\boldsymbol z),
    \quad \boldsymbol\lambda\in L.
\end{align}
The zeros repeat under the same translations. Since a nonzero
torus state has exactly $N$ Husimi zeros counted with
multiplicity, each repeating cell contains $N/r=d_L$ zeros.
For \(d_L=1\), $N=N_{\mathrm{cl}}$ would imply \(L=H\). The Husimi zero set therefore forms a single affine lattice, 
\begin{align}
 \mathcal Z_\psi=\boldsymbol\delta+H,   
\end{align}
where \(\boldsymbol\delta\) is the Husimi zero offset.  For $d_L>1$, it consists of a repeated motif of $d_L$ zeros, 
\begin{align}
  \mathcal Z_\psi=\bigcup_{\mu=1}^{d_L}  (\boldsymbol\delta_\mu+L),
\end{align}
whose positions within the primitive cell depend on the state. The ordered zero patterns complement the crystalline Husimi functions, and the two share the same translation geometry.

\begin{figure}
    \centering
    \includegraphics[width=\linewidth]{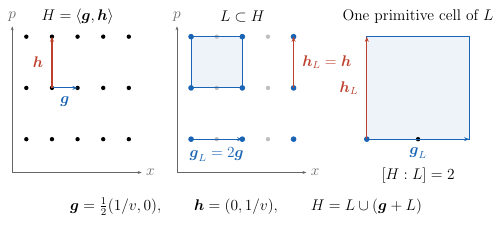}
    \caption{Classical lattice $H$, its square subgroup $L$, and a primitive cell of $L$. The generators
$\boldsymbol g_L=2\boldsymbol g$ and $\boldsymbol h_L=\boldsymbol h$
give the coset decomposition $H=L\cup(\boldsymbol g+L)$
with index $[H:L]=2$.}
    \label{fig:classical-subgroup}
\end{figure}

For the present map, a convenient subgroup follows directly from the classical generators given in Eq.~\eqref{eq:column-generators}:
\begin{equation}
\label{eq:square-translation-subgroup}
    \boldsymbol g_L
    =\eta\boldsymbol g-s\boldsymbol h=\begin{pmatrix}1/v\\0\end{pmatrix},\quad
    \boldsymbol h_L=\boldsymbol h=\begin{pmatrix}0\\1/v\end{pmatrix}.
\end{equation}
This square subgroup has $r=v^2$ and index $[H:L]=\eta$.
Indeed,
\begin{align}
    H=\bigcup_{j=0}^{\eta-1}(j\boldsymbol g+L),
\end{align}
so its square cell contains $\eta$ classical lattice sites.
When $N=N_{\mathrm{cl}}$, a quantum state with this symmetry
also has $d_L=\eta$ zeros per primitive cell. Fig.~\ref{fig:classical-subgroup} schematically illustrates the construction of subgroups from a classical lattice. The classical subgroup is decomposed as \(H=L\cup(\boldsymbol g+L)\), so each primitive cell of the square subgroup \(L\) contains two classical sites. When \(N=N_{\mathrm{cl}}\), a state in a fixed \(L\)-translation sector also has two Husimi zeros per cell, although their positions do not need to coincide with the classical sites.

To construct the translation sectors explicitly, first consider a rectangular subgroup
\begin{equation}
    L=\left\{\big(\frac j{L_x},\frac q{L_p}\big):
    0\le j<L_x,;0\le q<L_p\right\},
\end{equation}
where $L_x,L_p$ are positive integers, $r=L_xL_p$, and
$N=d_LL_xL_p$. On the previously defined position grid
$x_j=(j+\theta_p)/N$, an orthonormal sector basis is
\begin{equation}
 \label{eq:position-comb-basis}
    |C_u^{\rho,\mu}\rangle
    =\frac1{\sqrt{L_x}}
    \sum_{\nu=0}^{L_x-1}
    e^{2\pi i(\mu+\theta_x)\nu/L_x}
    \left|x_{\rho+L_pu+d_LL_p\nu}\right\rangle,   
\end{equation}
where \(\rho=0,\ldots,L_p-1\) and \(\mu=0,\ldots,L_x-1\) label the translation sectors, while \(u=0,\ldots,d_L-1\) enumerates its basis states. Each vector is a superposition of equally spaced position states with
prescribed relative phases, called a position-comb state,
or comb. 

\begin{figure}
    \centering
    \includegraphics[width=\linewidth]{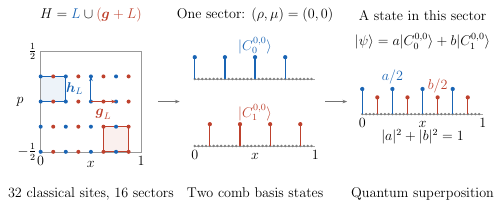}
    \caption{Classical lattice \(H=L\cup(\boldsymbol g+L)\), two position comb states in a fixed translation sector, and their superposition. Blue and red distinguish the two cosets and the corresponding position supports of the combs.}
    \label{fig:comb}
\end{figure}

These comb states satisfy
\begin{subequations}
 \begin{align}
    \hat T_x(1/L_x)|C_u^{\rho,\mu}\rangle
    &=e^{-2\pi i(\mu+\theta_x)/L_x}|C_u^{\rho,\mu}\rangle,\\
    \hat T_p(1/L_p)|C_u^{\rho,\mu}\rangle
    &=e^{2\pi i(\rho+\theta_p)/L_p}|C_u^{\rho,\mu}\rangle.
\end{align}   
\end{subequations}
A normalized state in this sector has the expansion
$|\psi\rangle=\sum_u c_u|C_u^{\rho,\mu}\rangle$,
with $\sum_u|c_u|^2=1$. The sector labels fix its translation
phases, while the coefficients $c_u$ determine the zero motif
within each cell. Fig.~\ref{fig:comb} illustrates the case \(d_L=2\), showing the two comb basis states and their superposition. For an oblique subgroup, common eigenstates
of its generating translations can be constructed directly or
obtained as combinations of combs from a rectangular subgroup.

\subsection{Exact crystalline eigenstates}
Classical invariant lattices and quantum translation sectors identify candidate crystalline states. Their exact existence is determined by the action of the full propagator on the corresponding comb subspaces. For a fixed sector, let \(C\in\mathbb C^{N\times d_L}\) contain its orthonormal basis vectors as columns. With the sector labels suppressed, define
\begin{equation}
P_C=CC^\dagger,\quad M=C^\dagger U_NC,\quad R=(I_N-P_C)U_NC,
\end{equation}
where $I_N$ is the identity on $\mathcal H_N$.
Since \(U_NC=CM+R\), a normalized state \(C\boldsymbol c\) is an exact eigenstate if and only if
\begin{align}
    M\boldsymbol c=e^{i\phi}\boldsymbol c,
    \quad R\boldsymbol c=0.
\end{align}
When $R=0$, the entire sector is invariant $U_N$, and $M$ is unitary. Each eigenvector $\boldsymbol c$ of $M$ gives the comb basis coefficients of an exact eigenstate $C\boldsymbol c$ of the full propagator, the Husimi function then inherits the translation periodicity of the sector.

Take $L$ to be the square subgroup of $H$ defined in
Eq.~\eqref{eq:square-translation-subgroup}. Its position and momentum spacings are both $1/v$, so $L_x=L_p=v$ and $N=d_LL_x^2$. For even $N$ and periodic boundary conditions, the matrix elements of the reference propagator follow from Eq.~\eqref{eq:quantum_map} or Eq.~\eqref{eq:floquet_matrix} as
\begin{equation}
   (U_N)_{j'j}
    =\frac{e^{-i\pi/4}}{\sqrt N}
    \exp\!\big[
        \frac{i\pi(j'-j)^2}{N}
        +2\pi iNk\,h_0(j/N)
    \big].   
\end{equation}
The comb $|C_u^{\rho,\mu}\rangle$ occupies the sites
$x_\nu=j_\nu/N$, where $j_0=\rho+L_pu$ is the index of the first occupied site,  and
$j_\nu=j_0+(N/L_x)\nu$. 

To construct exact invariant comb subspaces, we require the kicking phases on the occupied sites
to coincide with those of a quadratic potential, 
\begin{align}
    e^{2\pi iNk h_0(x_\nu)}
    =e^{i\pi Nkx_\nu^2},
    \quad x_\nu=j_\nu/N.
\end{align}
For integer $k$ and even $N$, this condition
holds automatically on the outer branches.
On the central branch, it requires
\begin{equation}
\label{eq:match}
    Nk(x_\nu-\frac14)^2
    \in\mathbb Z,\quad x_\nu\in I_2.
\end{equation}
This additional phase-matching condition
restricts the admissible comb supports and,
as shown below, determines the parity
restrictions in the exact constructions.


Substituting this identity into the action of $U_N$ on the comb
and factoring out the phase at $\nu=0$ gives
\begin{align}
   & \langle x_{j'}|U_N|C_u^{\rho,\mu}\rangle
    =\frac{e^{i(\Phi_{j'j_0}-\pi/4)}}{\sqrt{NL_x}}
    \nonumber\\
    &\quad\times\sum_{\nu=0}^{L_x-1}
    \exp\!\big[
        \frac{2\pi i\nu}{L_x}A_{j'j_0}
        +i\pi(k+1)d_L\nu^2
    \big],
\end{align}
where
\begin{subequations}
 \begin{align}
    \Phi_{j'j_0}
    &=\frac{\pi}{N}\bigl[(j'-j_0)^2+kj_0^2\bigr],\\
    A_{j'j_0}
    &=(k+1)j_0-j'+\mu.
\end{align}   
\end{subequations}
Since $\nu^2\equiv\nu\pmod{2}$, the sum is geometric. It equals
$L_x$ when
\begin{equation}
\label{eq:comb-support}
    j'\equiv (k+1)\rho+\mu
    +\frac{(k+1)d_LL_x}{2}\pmod{L_x},    
\end{equation}
and vanishes elsewhere. 

For the resulting state to remain in the original sector, this congruence must reduce to $j'\equiv\rho\pmod{L_x}$.
We then write $j'=\rho+L_xu'+d_LL_x\ell$, where $u'$ labels the output comb and $\ell$ enumerates its occupied sites. The phase factor between successive occupied sites is $e^{i\pi d_L}$. Matching
this factor to $e^{2\pi i\mu/L_x}$ and imposing the support
condition gives 
\begin{subequations}
 \begin{align}
    \mu\equiv{d_LL_x}/{2}\pmod{L_x},\\
    k(\rho+{d_LL_x}/{2})\equiv0\pmod{L_x}.   
\end{align} 
\end{subequations} 
 When both conditions hold, the coefficient at the first occupied
site of each output comb determines the corresponding entry of $M$:
\begin{align}
   &U_N|C_u^{\rho,\mu}\rangle
    =\sum_{u'=0}^{d_L-1}M_{u'u}|C_{u'}^{\rho,\mu}\rangle,\nonumber\\
    &M_{u'u}
    =\frac{e^{-i\pi/4}}{\sqrt{d_L}}
    \exp\!\big[
        \frac{i\pi}{d_L}
        \big((u'-u)^2
        +k(u+\frac{\rho}{L_x})^2\big)
    \big].     
\end{align}

On the left and right branches of $h_0$, the kick phases match
on the periodic grid for even $N$ and integer $k$. On the central
branch, phase-matching in Eq.~\eqref{eq:match} becomes
\begin{equation}
   Nk(x_\nu-\tfrac14)^2
    =
    \frac{k}{d_L}
    (u+\frac{\rho}{L_x}+d_L\nu-\frac{d_LL_x}{4})^2
    \in\mathbb Z   
\end{equation}
at each occupied site. This condition determines the
allowed parity of $m$ in the constructions below.
We apply the condition to $k=2$ and $k=3$ by choosing
$N=N_{\mathrm{cl}}$. Since $N=d_Lv^2$ and
$N_{\mathrm{cl}}=\eta v^2$, we have $d_L=\eta$,
with candidate dimensions determined by the classical
lattice families in Eq.~\eqref{eq:classical-arith}.

\paragraph{Case $k=2$.}
Write $N=\eta m^2$, with $\eta=1,2$, so that $L_x=m$ and
$d_L=\eta$. For $\eta=1$, even $N$ requires even $m$.
The central branch condition
$2(\nu+\rho/m-m/4)^2\in\mathbb Z$ fixes
$\rho/m=\varepsilon_m\equiv m/4\pmod 1$, with
$0\leq\varepsilon_m<1$, and the return conditions give $\mu=m/2$.
The restricted matrix and the corresponding normalized eigenstate are
\begin{align}
   M_{00}
    &=e^{-i\pi/4}e^{2\pi i\varepsilon_m^2},\\
    |\psi_\phi\rangle
    &=|C_0^{\rho,\mu}\rangle
    =\frac{1}{\sqrt m}\sum_{\nu=0}^{m-1}(-1)^\nu
    \big|x=\frac{\nu+\varepsilon_m}{m}\big\rangle.
\end{align}
The eigenphase $\phi=-\pi/4+2\pi\varepsilon_m^2$ is $-\pi/4$
for $m\equiv0\pmod4$ and $\pi/4$ for $m\equiv2\pmod4$. For $\eta=2$, the choice $\rho=\mu=0$ satisfies both return
conditions. The central branch condition
$(u+2\nu-m/2)^2\in\mathbb Z$ selects even $m$. In the basis
\begin{equation}
    |C_u\rangle
    =\frac{1}{\sqrt m}\sum_{\nu=0}^{m-1}
    \big|x=\frac{u+2\nu}{2m}\big\rangle,
    \quad u=0,1,
\end{equation}
the restricted matrix is
\begin{equation}
    M=\frac{e^{-i\pi/4}}{\sqrt2}
    \begin{pmatrix}
        1&-i\\
        i&-1
    \end{pmatrix}.
\end{equation}
Since $M$ has zero trace and $M^2=-iI_2$, its eigenphases are
$-\pi/4$ and $3\pi/4$. The corresponding normalized eigenstates are
\begin{equation}
    |\psi_\phi\rangle
    =\frac{1+e^{i\phi}}{2}|C_0\rangle
     +\frac{1-e^{i\phi}}{2}|C_1\rangle,
    \ \phi=-\frac{\pi}{4},\ \frac{3\pi}{4}.
\end{equation}

\begin{figure*}
    \centering
    \includegraphics[width=1.0\linewidth]{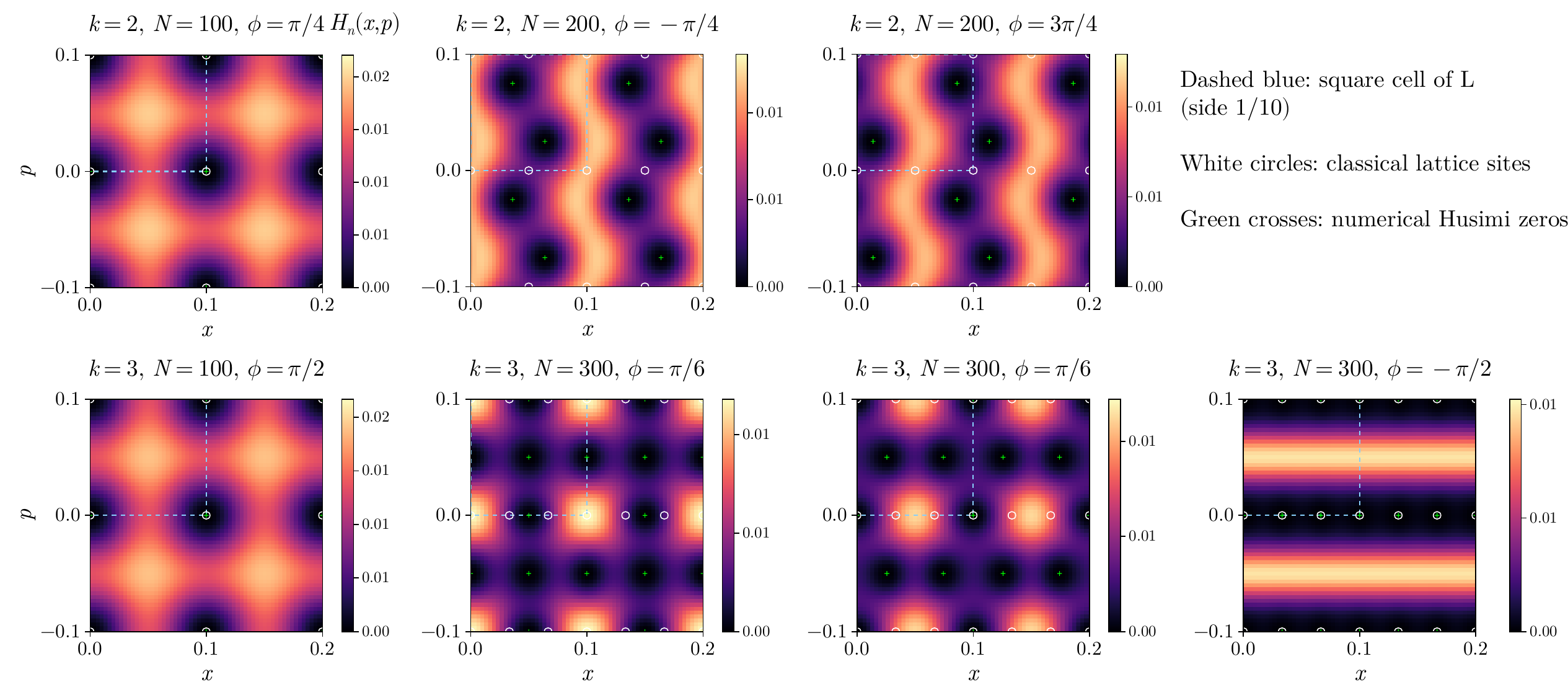}
    \caption{Zooms of the Husimi functions in Fig.~\ref{fig:all}.  White circles mark classical lattice sites, green crosses mark numerically located Husimi zeros, and dashed squares outline primitive cells of $L$.}
    \label{fig:zoom}
\end{figure*}

\paragraph{Case $k=3$.}
Write $N=4\eta m^2$, with $\eta=1,3$, so that $L_x=2m$ and
$d_L=\eta$. The choice $\rho=\mu=m$ satisfies both return
conditions. The central branch condition becomes $\frac{3}{\eta} \left(u+\frac12+\eta\nu-{\eta m}/{2}\right)^2
    \in\mathbb Z$,
which selects odd $m$. The basis combs are
\begin{equation}
    |C_u\rangle
    =\frac{1}{\sqrt{2m}}\sum_{\nu=0}^{2m-1}(-1)^\nu
    \big|x=\frac{u+\tfrac12+\eta\nu}{2\eta m}\big\rangle,
\end{equation}
where $u=0,\ldots,\eta-1$. The reduced matrix elements are
\begin{equation}
    M_{u'u}=\frac{e^{-i\pi/4}}{\sqrt{\eta}}
    \exp\!\big[
        \frac{i\pi}{\eta}
        \bigl((u'-u)^2+3(u+\tfrac12)^2\bigr)
    \big].
\end{equation}
For $\eta=1$, this gives $M_{00}=i$. The single comb
$|\psi_{\pi/2}\rangle=|C_0\rangle$ is therefore an exact
eigenstate with eigenphase $\pi/2$. For $\eta=3$, the reduced matrix is
\begin{equation}
    M=\frac{1}{\sqrt3}
    \begin{pmatrix}
        1&w&-w\\
        w&1&w\\
        -w&w&1
    \end{pmatrix},
    \quad w=e^{i\pi/3}.
\end{equation}
The vector $(1,-1,1)^{\mathsf T}$ has eigenvalue
$(1-2w)/\sqrt3=-i$. Its two-dimensional orthogonal complement
has eigenvalue $(1+w)/\sqrt3=e^{i\pi/6}$. An orthonormal
eigenbasis of the comb sector is
\begin{align}
    |\psi_{-\pi/2}\rangle
    &=\frac{|C_0\rangle-|C_1\rangle+|C_2\rangle}{\sqrt3},\nonumber\\
    |\psi_{\pi/6}^{(1)}\rangle
    &=\frac{|C_0\rangle-|C_2\rangle}{\sqrt2},\nonumber\\
    |\psi_{\pi/6}^{(2)}\rangle
    &=\frac{|C_0\rangle+2|C_1\rangle+|C_2\rangle}{\sqrt6}.
\end{align}
The last two states span the doubly degenerate
$\phi=\pi/6$ eigenspace within the comb sector.

The exact comb constructions realize the quantum families in
Eq.~\eqref{eq:quantum-arith} by choosing $N=N_{\mathrm{cl}}=|H|$
from the classical families in Eq.~\eqref{eq:classical-arith}
and imposing the corresponding quantum parity restrictions.
Each primitive cell of the square subgroup $L\subseteq H$
then contains $\eta=|H|/|L|$ classical sites and
$d_L=N/|L|=\eta$ Husimi zeros.
If the Husimi function of an exact comb eigenstate is periodic
under the full lattice $H$, translating any zero
$\boldsymbol\delta$ by the $N$ elements of $H$ gives $N$ distinct
zeros. Thus $\mathcal Z_\psi=\boldsymbol\delta+H$ has one simple
zero per primitive cell of $H$. If $J_\sigma H=H$ and
$(J_\sigma-I)\boldsymbol\delta+\boldsymbol c_\sigma\in H$
for every branch $\sigma$, the classical map permutes the zeros.
The exact square combs at $N=100$ for $k=2$ and $k=3$ and the
exact rectangular stripe at $k=3$, $N=300$, and $\phi=-\pi/2$
all have $\boldsymbol\delta=0$ modulo $H$. As shown in the zooms in
Fig.~\ref{fig:zoom}, the exterior zeros of the corresponding
island-resolved states lie close to the sites of $H$.

When periodicity is reduced to $L$, several zeros can form
a motif within each primitive cell. At $k=2$ and $N=200$,
the two exact eigenstates have staggered pairs of zeros, as
seen in the exterior patterns in Fig.~\ref{fig:zoom}. The two
classical sites in the same cell share a momentum coordinate,
so a translation of $H$ cannot reproduce the staggered pair.
At $k=3$, $N=300$, and $\phi=\pi/6$, the two plotted states
show distinct three-zero motifs within the square cell of $L$.
In the same eigenphase, a basis adapted to the translation of the position 
by $1/30$ in the exact comb eigenspace restores the full
periodicity of $H$. Each of these basis states has one zero per
rectangular cell on a classically invariant translation of $H$.

Thus, the classical invariant lattice provides the translation periods of the Husimi zeros. With one zero per primitive cell of the full lattice and a classically admissible offset, the zeros coincide with the classical lattice sites. When a primitive cell contains several zeros, their arrangement depends on how the comb states are superposed and may differ from the arrangement of the classical sites.

\subsection{Effects of boundary conditions and branch phases}
\label{sec:phases}
The preceding subsection gives the exact combs at $k=2$ and $k=3$ for periodic boundary conditions and zero branch phases. The classical lattice families in Eq.~\eqref{eq:classical-arith} admit both parities of $m$. Using the Floquet operator in Eq.~\eqref{eq:floquet_phase_variant}, We now examine how the boundary twists \(\bm{\theta}\) and branch phases \(\bm{\alpha}\) affect the existence of comb eigenstates and the arithmetic restrictions on the Hilbert-space dimension.

The free shear fixes $\theta_x\equiv N/2\pmod 1$, as shown in
Eq.~\eqref{eq:phase-x}. This follows from the torus compatibility requirement discussed by Hannay and Berry for linear torus maps. The position boundary condition is therefore periodic for even $N$
and antiperiodic for odd $N$. The shear leaves $\theta_p$ free.
As discussed in Sec.~\ref{sec:symmetries}, reflection symmetry under $\hat R$ further requires
$2\theta_x\equiv 2\theta_p\equiv 0\pmod 1$ and
$\alpha_1\equiv\alpha_3\pmod{2\pi}$. The momentum boundary condition
can therefore be periodic ($\theta_p=0$) or antiperiodic
($\theta_p=\tfrac12$) for either parity of $N$. The exact comb
construction also requires the combs to return to their original
translation sector. At $k=3$, for example, the admissible twist
$(\theta_x,\theta_p)=(0,\tfrac12)$ adds a half-integer shift
$k\theta_p=3/2$ to the Fourier support condition in Eq.~\eqref{eq:comb-support}, which cannot
be absorbed by the integer sector labels.

Adding the same phase to all three branches multiplies the Floquet
operator by an overall global phase and leaves its eigenstates unchanged.
With equal outer phases, we may therefore set $\alpha_1=\alpha_3=0$.
On the occupied outer sites, the kick already matches the quadratic
phase used in the comb construction. On the central branch, matching
requires
\begin{equation}
\alpha_2\equiv 2\pi Nk\left(x_\nu-\tfrac14\right)^2
\pmod{2\pi},
\ x_\nu\in I_2,
\end{equation}
at every occupied site $x_\nu$. A single central phase suffices
when the mismatch is constant modulo $2\pi$ across these sites.

At $k=2$ and odd $m$, the square family $N=m^2$ requires
$\theta_x=\tfrac12$. The exact comb is obtained with
$\alpha_2=\pi/4$ for either $\theta_p=0$ or $\theta_p=\tfrac12$. For $N=2m^2$, the dimension is even for both parities of $m$. The odd-$m$ combs are obtained under periodic boundary conditions with $\alpha_2=\pi/2$. 

At $k=3$, both $N=4m^2$ and $N=12m^2$ are even, so periodic
boundary conditions can be used for both parities of $m$.
The odd-$m$ combs satisfy the matching condition with zero branch phases. For even $m$, the central matching expression in the preceding subsection has fractional part $3/(4\eta)$ at each occupied central site, where $N=4\eta m^2$. The compensating phase is therefore $\alpha_2=3\pi/2$ for $N=4m^2$ and $\alpha_2=\pi/2$ for $N=12m^2$.

\begin{table}
    \centering
    \caption{Boundary twists $(\theta_x,\theta_p)$ and added branch phases $(\alpha_1,\alpha_2,\alpha_3)$ supporting exact comb
    eigenstates.}
    \label{tab:comb-phases}
    \small
    \setlength{\tabcolsep}{3pt}
    \renewcommand{\arraystretch}{1.2}
    \begin{tabular}{@{}l|lc|cc@{}}
     
        & $N$ & $m$ & $(\theta_x,\theta_p)$
            & $(\alpha_1,\alpha_2,\alpha_3)$ \\
        \hline
        & $m^2$ or $2m^2$ & even & $(0,0)$ & $(0,0,0)$ \\
        $k=2$ & $m^2$ & odd
            & $(\tfrac12,0)$ or $(\tfrac12,\tfrac12)$
            & $(0,\pi/4,0)$ \\
        & $2m^2$ & odd & $(0,0)$ & $(0,\pi/2,0)$ \\
        \hline
        & $4m^2$ or $12m^2$ & odd & $(0,0)$ & $(0,0,0)$ \\
        $k=3$ & $4m^2$ & even & $(0,0)$ & $(0,3\pi/2,0)$ \\
        & $12m^2$ & even & $(0,0)$ & $(0,\pi/2,0)$ \\
          \hline
    \end{tabular}
\end{table}

Table~\ref{tab:comb-phases} summarizes the boundary conditions and branch phases that support exact combs. Reflection symmetry leaves the relative central phase $\alpha_2$ free, while exact comb closure requires both phase-matching on the occupied central sites and return to the original translation sector. The choices listed in the table realize exact combs for both parities of $m$ within the same classical lattice families. In the next subsection, we return to the reference quantization and examine how a global comb mixes with island-supported states in the same resonant cluster.

\subsection{Resonant interference and suppression of island weight}
\begin{figure}[h]
    \centering
    \includegraphics[width=\linewidth]
    {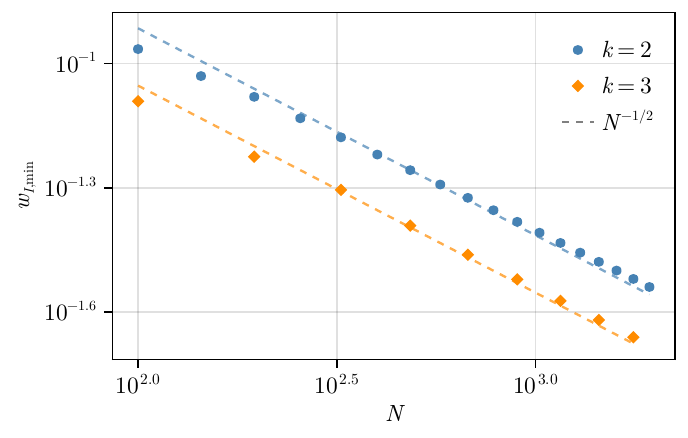}
    \caption{Husimi weight inside the regular island for island-resolved crystalline eigenstates at $k=2,3$ for $N=4m^2$ (odd $m$ at $k=3$). Dashed lines indicate  $N^{-1/2}$ scaling.}
    \label{fig:island-weight-scaling}
\end{figure}

The island-resolved states in Fig.~\ref{fig:all} retain crystalline order outside the regular island while carrying little Husimi weight inside it. Figure~\ref{fig:island-weight-scaling} shows how this suppression scales with $N$ at $k=2$ and $k=3$ along the family $N=4m^2$, with $m$ restricted to odd values at $k=3$. Each point gives the minimum island weight in the corresponding comb eigenphase cluster. For both maps, the observed decay is consistent with the $N^{-1/2}$ reference scaling, particularly at larger $N$.

\begin{figure}
    \centering
    \includegraphics[width=0.9\linewidth]{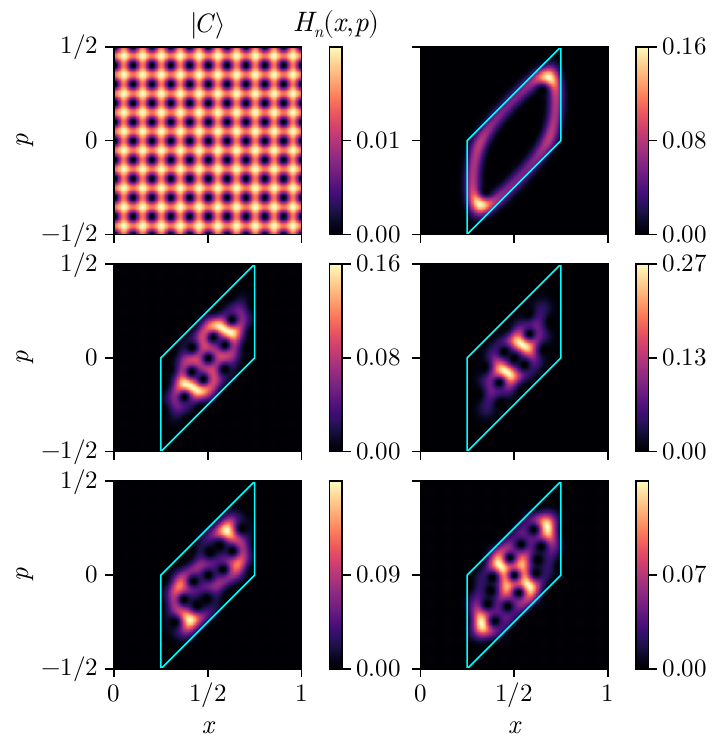}
    \caption{Husimi functions of the exact global comb $|C\rangle$ (first panel) and five orthogonal companion states in the $\phi=\pi/4$ eigenphase cluster at $k=2$ and $N=100$. Compare with the raw and island-resolved bases of the same cluster in Figs.~\ref{fig:cluster-raw} and \ref{fig:cluster-island}, respectively.}
    \label{fig:seeded-comb}
\end{figure}

To examine the origin of this suppression, consider the exact global comb within the same cluster. The comb satisfies $P|C\rangle=|C\rangle$, where $P=WW^\dagger$ projects onto the cluster, and can therefore be reconstructed as $|C\rangle=W\boldsymbol c$, with $\boldsymbol c=W^\dagger|C\rangle$. Figure~\ref{fig:seeded-comb} shows the reconstructed comb and five orthogonal companion states at $k=2$, $N=100$, and $\phi=\pi/4$. Together with Figs.~\ref{fig:cluster-raw} and \ref{fig:cluster-island}, this figure shows different bases of the same cluster reveal different structures: the comb reconstruction recovers crystalline order across the torus, while the island-resolved approach isolates the crystalline pattern predominantly in the chaotic component.

The island-resolved approach minimizes the integrated intensity of the coherent sum inside the island. A normalized cluster state can be written as $|\psi\rangle=a|C\rangle+b|r\rangle$, where $|r\rangle$ is normalized and orthogonal to the comb. Its island weight is
\begin{equation}
 w_{\mathcal I}
=|a|^2w_{\mathcal I,C}+|b|^2w_{\mathcal I,r}
+2\operatorname{Re}[
a^*b\langle C|A_{\mathcal I}|r\rangle].   
\end{equation}
Although $|C\rangle$ and $|r\rangle$ are orthogonal on the full torus, their coherent state amplitudes can overlap inside the island. The last term can be negative and measures the reduction in island weight due to destructive interference.

\begin{figure}
    \centering
    \includegraphics[width=\linewidth]{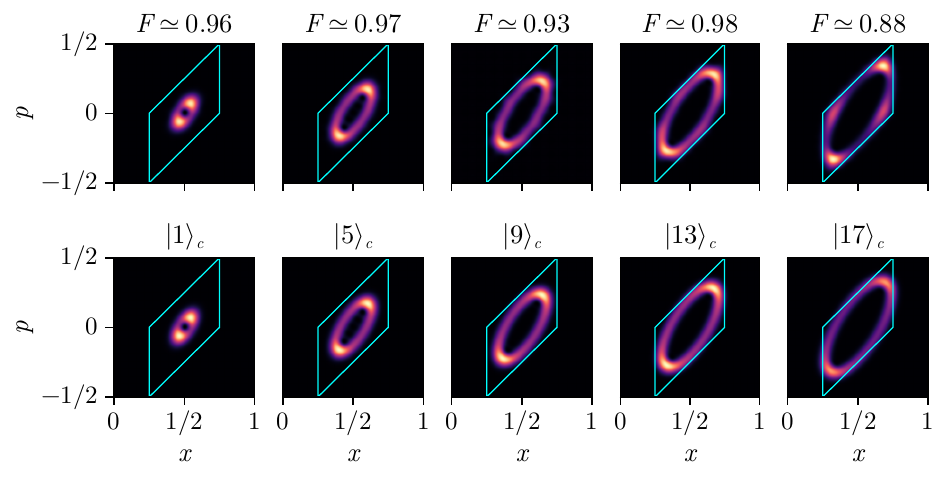}
    \caption{Husimi functions of the rotated cluster states (top) and the analytical resonant modes $n=1,5,9,13,17$ (bottom) at $k=2$, $N=100$, and $\phi=\pi/4$. Each pair shares a color scale.}
    \label{fig:fock-alignment}
\end{figure}

The companion component $|r\rangle$ is a superposition of the five basis states orthogonal to the comb. To identify its connection to the central dynamics, recall that the exact comb phases belong to the auxiliary resonance sets described in Sec.~\ref{sec:resonant}. As follows from Eqs.~\eqref{eq:resonant-phase}-\eqref{eq:phase-k3}, successive oscillator quantum numbers within a resonance class differ by $4$ at $k=2$ and by $3$ at $k=3$. For the $\phi=\pi/4$ cluster at $k=2$ and $N=100$, Fig.~\ref{fig:fock-alignment} compares an optimally rotated basis of the companion subspace with the resonant Fock modes $|n\rangle_{\mathrm c}$ defined in Eq.~\eqref{eq:fock-mode}, for $n=1,5,9,13,17$. As in the approximation for torus coherent states discussed in the Appendix~\ref{app2}, the periodic copies are negligible for these modes. The reference vectors are therefore obtained by sampling the auxiliary wavefunctions in the original position coordinate and normalizing them on the torus grid.
The fidelity $F$, given by the squared modulus of the overlap, quantifies the agreement for each pair. The alignment procedure is described in Appendix~\ref{app3}. This agreement supports approximating $|r\rangle$ by a coherent superposition of the five analytical modes. The accuracy of this approximation for a particular $|r\rangle$ depends on its expansion coefficients.

For both $k=2$ and $k=3$, the comb eigenphase identifies the
oscillator resonance class relevant to the cancellation.
Appendix~\ref{app3} derives the corresponding Bargmann selection rule and illustrates the island geometry in the auxiliary oscillator coordinates $(Q,P)$, obtained from the original torus coordinates $(x,p)$ through
Eq.~\eqref{eq:transform-coord}. In the $(Q,P)$ plane, the oscillator orbits are circles, and the island is square at $k=2$ and hexagonal at $k=3$. The largest circle inscribed in each island sets a semiclassical cutoff for the Fock modes. Modes below this cutoff account for much of the cancellation within the circle, and additional cluster states can improve cancellation toward the corners. The observed $N^{-1/2}$ decay is consistent with the numerical results showing incomplete cancellation near the island boundary. The coherent state whose width is set by $\sqrt{\hbar}\propto N^{-1/2}$ provides a natural scale for this boundary region.

Since the same resonant cluster that allows the interior amplitude to be suppressed contains the global comb, to isolate the comb in the Floquet spectrum, we can lift the resonance with a perturbation that preserves its translation symmetry. For the square comb at $N=m^2$, the perturbation $\cos(2\pi m x)+\cos(2\pi m p)$ preserves the comb because it is a common eigenstate of the two generating translations in Eq.~\eqref{eq:translation}. If its eigenphase separates from the rest of the cluster, the comb becomes an isolated eigenstate with crystalline order in both the regular island and the chaotic component. It contributes a fraction $N^{-1}$ of the Floquet eigenstates, which vanishes in the semiclassical limit, consistent with Percival's conjecture.

\section{Crystalline eigenstates in the fully chaotic regime}
\label{sec:full}
In the previous section, we constructed crystalline eigenstates under periodic boundary condition by matching the Hilbert space dimension $N$ to the number of classical lattice sites $N_{\mathrm{cl}}$, subject to additional parity restrictions within each classical arithmetic family. Their Husimi functions inherit the periodicity of the classical lattice. At $k=2$ and $k=3$, where the classical phase space is sharply divided into a regular island and a chaotic component, the exact global crystalline eigenstates constructed from the quantum comb states share the resonance phases of the island. Within a cluster, a suitable choice of basis reveals crystalline order predominantly inside or outside the regular island. In this section, we examine the fully chaotic regime at $k=4$, where the regular island collapses to a measure zero family of marginally unstable period-two orbits, as discussed in Sec.~\ref{sec:classical-1}. Consequently, the resonant clusters associated with the regular island also disappear.

\begin{figure*}
    \centering
    \includegraphics[width=0.82\linewidth]{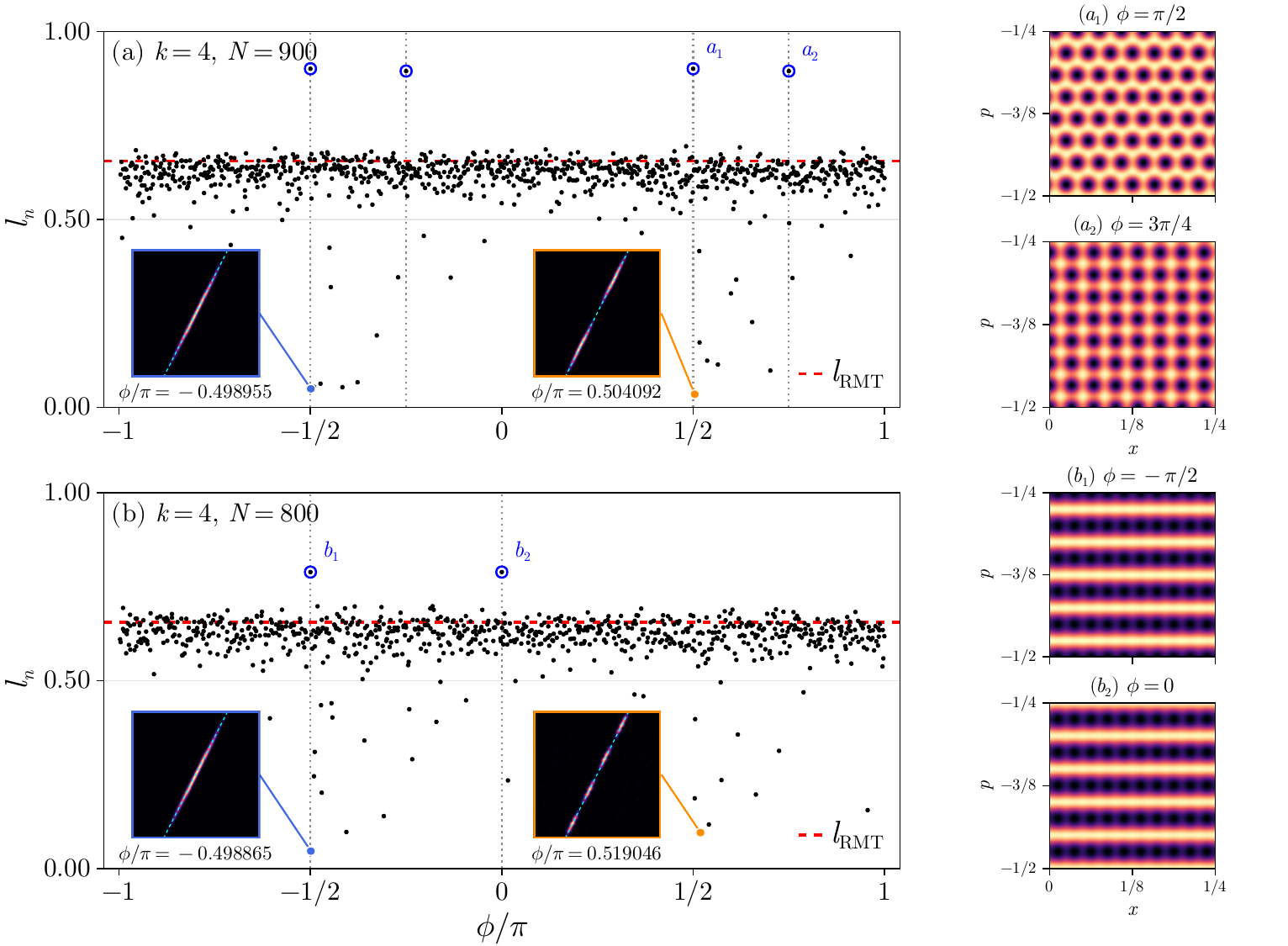}
    \caption{Entropy localization length $l_n$ versus eigenphase $\phi/\pi$ at $k=4$ for (a) $N=900$ and (b) $N=800$. Blue circles mark crystalline eigenstates at the comb phases indicated by dotted lines; labeled examples are shown in the cropped Husimi panels on the right. The red dashed line gives the random state prediction $l_{\mathrm{RMT}}$. Insets show selected two lowest $l_n$ states scarred along the period-two family marked in cyan. Each Husimi panel uses an independent color scale, with brighter colors indicating higher intensity.}
    \label{fig:k4}
\end{figure*}

In Sec.~\ref{sec:classical-invariant-lattices}, we derived the arithmetic conditions for the existence of classical invariant lattices at integer $k$, given in Eq.~\eqref{eq:classical-lattice-arithmetic}, and identified the admissible lattice geometries. At $k=4$, it follows that $N_{\mathrm{cl}}=\eta v^2=m^2$ and $2m^2$, without a parity restriction on $m$, as in $k=2$. Their geometries are determined by $N_{\mathrm{cl}}=\eta v^2$, where $\eta=1,2,4,8$ and the allowed column displacements are $s=0$, $0$, $\{0,2\}$, and $\{2,6\}$, respectively. These choices include square, rectangular, and oblique lattices, so that a given lattice size can support several geometries, as illustrated in Fig.~\ref{fig:lattice-generators}. The same comb construction as in Eq.~\eqref{eq:position-comb-basis} used at $k=2,3$ applies at $k=4$. Under periodic boundary conditions and zero branch phases, matching the kick phases on the central branch again selects even $m$. For $N=m^2$, the two alternating square combs are exact eigenstates at $\phi=-\pi/4$ and $3\pi/4$. The two uniform square combs span an invariant two-dimensional subspace whose eigenstate combinations have phases $\phi=\pm\pi/2$ and staggered zero patterns. For $N=2m^2$, the uniform two-comb sector is invariant, with reduced propagator
\begin{align}
 M=\frac{e^{-i\pi/4}}{\sqrt2}
\begin{pmatrix}
1&i\\ i&1
\end{pmatrix}.   
\end{align}
Its symmetric and antisymmetric combinations give rectangular crystalline states at $\phi=0$ and $-\pi/2$, respectively.

Figure~\ref{fig:k4} identifies these exact crystalline states that have the largest localization lengths of entropy, substantially exceeding the prediction of random states $l_{\mathrm{RMT}}=e^{\gamma_e-1}\simeq0.6552$, around which most other states cluster, since the classical map is fully chaotic. The cropped Husimi panels show staggered and square patterns at $N=900$ and rectangular patterns at $N=800$. These crystalline eigenstates provide explicit examples of semiclassical equidistribution, with
$N H_n(x,p)\,dx\,dp \to dx\,dp$ as
$N\to\infty$ along the admissible sequence of dimensions, in fully chaotic systems without random state fluctuations. The same comb construction also gives crystalline eigenstates at other integer values $k>4$, provided that the phase-matching and sector-invariance conditions are satisfied.

Some states have localization lengths well below $l_{\mathrm{RMT}}$. The most strongly localized states lie near $\phi=\pm\pi/2$ and exhibit pronounced scarring along the marginally unstable period-two family, as shown in the insets. Appendix~\ref{app4} explains why the strong scarring from periodic-two MUPOs occur near these eigenphases. Other states with small localization lengths may be scarred by unstable periodic orbits. As found for $k=2$ and $k=3$ in Sec.~\ref{sec:phases}, the existence of exact combs at $k=4$ also depends on the boundary twists and branch phases. Table~\ref{table2} in Appendix~\ref{app4} summarizes the phase choices that support exact combs at $k=4$.

\section{Summary and outlook}
\label{sec:summary}
We have analytically constructed exact crystalline eigenstates of a piecewise-linear quantum map on the torus, in both the mixed and fully chaotic regimes. Arithmetic constraints on the number of points in classical invariant lattices determine candidate Hilbert space dimensions, while additional quantum phase-matching conditions further restrict the admissible dimensions. The classical lattices provide the translation periods of the crystalline eigenstates, whose Husimi zero patterns range from translated copies of the classical lattices to repeating cells containing several zeros, with their arrangement determined by the superposition of comb states. 

The existence of crystalline eigenstates depends on the choice of quantization. For the piecewise-linear map on the torus, two types of phase freedom are introduced: the boundary twists associated with quasiperiodic boundary conditions in position and momentum, and the relative branch phases arising from additive constants in the piecewise-defined kicking potential. Both leave the classical dynamics unchanged away from the branch boundaries, but affect whether comb states return to their translation sectors under the Floquet evolution. Suitable choices of these phases allow for exact crystalline eigenstates to exist at a broader range of Hilbert space dimensions allowed by the arithmetic properties of classical invariant lattices.
 
In the mixed regime, global crystalline states share resonant eigenphase clusters with island-supported states. Minimizing the Husimi weight within the island selects superpositions that suppress the interior amplitude through destructive interference while retaining crystalline order in the chaotic component. The minimum island weight decays approximately as $N^{-1/2}$ over the dimensions studied. A perturbation that preserves the global comb can lift its degeneracy and isolate it as an exact eigenstate with crystalline order in both the regular and chaotic components. These exceptional states accounts for a fraction $N^{-1}$ of the Floquet eigenstates, consistent with Percival's conjecture in the semiclassical limit. In the fully chaotic regime, crystalline eigenstates exhibit entropy localization lengths substantially exceeding the random state prediction. These states become semiclassically equidistributed while retaining microscopic crystalline order.

Our results establish that crystalline eigenstates are not restricted to globally linear quantum maps and highlight the interplay between classical arithmetic structures and quantum phase compatibility. In mixed systems, their coexistence with island-supported states further establishes a connection between arithmetic invariance and semiclassical eigenstate separation. Deriving the observed island-weight scaling and characterizing the additional resonant states contributing to interior cancellation remain open problems.

\section{Acknowledgements}
We thank Marko Robnik for discussions. GPT-6.2 of OpenAI was used to assist with proofreading, language refinement, and formatting of numerical figures. This work was supported by the Slovenian Research and Innovation Agency (ARIS) under Grant P1-0306.

\appendix

\section{Equivalence of full map
and branchwise lattice invariance}
\label{app1}

\noindent\textit{Proof.}
Let $\mathcal L=\boldsymbol t+H$ be a finite
affine lattice satisfying
$\Omega(\mathcal L)=\mathcal L$. Using the column representation and lattice
generators introduced in
Eqs.~\eqref{eq:pos}--\eqref{eq:column-generators},
we have $N_{\mathrm{cl}}=\ell v$ with $v\mid\ell$, and hence
\begin{equation}
    N_{\mathrm{cl}}=\ell v\leq\ell^2.
\end{equation}
In the large lattice regime
$N_{\mathrm{cl}}\gg1$, this implies
$\ell\gg1$. Consequently, both the central and outer regions contain consecutive position columns, with the outer intervals connected by periodicity.

For each branch $\sigma=\pm1$, we can thus
choose two lattice points
$\boldsymbol z$ and
$\boldsymbol z+\boldsymbol g$
within the same branch.
Since their images belong to $\mathcal L$,
their difference satisfies
\begin{equation}
    J_\sigma\boldsymbol g
    =\Omega(\boldsymbol z+\boldsymbol g)
    -\Omega(\boldsymbol z)\in H.
\end{equation}
Likewise, because $\boldsymbol h$ leaves the
position coordinate unchanged, we obtain
\begin{equation}
    J_\sigma\boldsymbol h\in H.
\end{equation}
As $\boldsymbol g$ and $\boldsymbol h$
generate $H$, it follows that $
J_\sigma H\subseteq H$. Since $J_\sigma\in SL(2,\mathbb Z)$,
its action on the torus is invertible.
Therefore, $J_\sigma H=H$.

Now choose any
$\boldsymbol z=\boldsymbol t+\boldsymbol u
\in\mathcal L$, with $\boldsymbol u\in H$,
lying in branch $\sigma$.
Using $\Omega(\boldsymbol z)\in\mathcal L$
and $J_\sigma H=H$, we obtain
\begin{equation}
    (J_\sigma-I)\boldsymbol t
    +\boldsymbol c_\sigma\in H.
\end{equation}
Together, these conditions imply
\begin{equation}
    J_\sigma\mathcal L
    +\boldsymbol c_\sigma
    =\mathcal L,
    \qquad \sigma=\pm1.
\end{equation}
Thus, invariance under the full piecewise map
implies branchwise invariance.

The converse is immediate: if every affine
branch preserves $\mathcal L$, then the
piecewise map sends $\mathcal L$ into itself.
Since $\Omega$ is invertible and
$\mathcal L$ is finite, this gives
$\Omega(\mathcal L)=\mathcal L$.
\hfill$\square$

\section{Approximation and normalization of coherent state on torus}
\label{app2}
We express the coherent state on torus in
Eq.~\eqref{eq:coherent} as
$(2N)^{1/4}\mathcal E$, where
\begin{equation}
  \mathcal{E}=\sum_{\nu\in\mathbb{Z}}
    e^{-\pi N(\nu+x_j-x)^2}
    e^{-i\pi Np(2x_j-x+2\nu)}
    e^{2\pi i\nu\theta_x},   
\end{equation}
where $\Delta=x-x_j$ and the wrapped displacement
$r=\Delta-\lfloor\Delta+\tfrac12\rfloor$, so that $|r|=\operatorname{dist}(\Delta,\mathbb{Z})\le \frac{1}{2}$. For numerical evaluation, we can retain only the nearest-image term $\nu=\Delta-r$ which gives
\begin{align}
    \mathcal{E}_0
    =
    e^{-\pi Nr^2}
    e^{-i\pi Np(x-2r)}
    e^{2\pi i(\Delta-r)\theta_x}.
\end{align}
Since the phase factors have unit modulus, the absolute
truncation error is bounded by
\begin{align}
    |\mathcal{E}&-\mathcal{E}_0|
    \le
    \sum_{m=1}^{\infty}
    \left[
    e^{-\pi N(m-r)^2}
    +e^{-\pi N(m+r)^2}
    \right]
    \nonumber\\
    &\le
    2\sum_{m=1}^{\infty}
    e^{-\pi N(m-|r|)^2}\le
    \frac{2e^{-\pi N(1-|r|)^2}}
    {1-e^{-\pi N(2-2|r|)}}.
\end{align}
Using $|r|\le\tfrac12$, we obtain the uniform bound
\begin{align}
    |\mathcal{E}-\mathcal{E}_0|
    \le
    \frac{2e^{-\pi N/4}}{1-e^{-\pi N}}.
\end{align}
The single-term approximation therefore has exponentially
small absolute error as $N\to\infty$.

Regarding the normalization of coherent states on torus,
the periodization adopted above does not produce unit vectors. For large \(N\), distinct translated Gaussians have exponentially small overlap, thus
\begin{align}
  {}_{\mathbb{T}}\langle\alpha|\alpha\rangle_{\mathbb T}
\simeq
\sqrt{2N}\sum_{j=0}^{N-1}\sum_{\nu\in\mathbb Z}
e^{-2\pi N(x_j+\nu-x)^2}.  
\end{align}
Since \(x_j=(j+\theta_p)/N\), setting \(l=j+N\nu\) combines the two sums:
\begin{align}
\label{eq:norm}
  {}_{\mathbb{T}}\langle\alpha|\alpha\rangle_{\mathbb T}
&\simeq
\sqrt{2N}\sum_{l\in\mathbb Z}
e^{-2\pi N[(l+\theta_p)/N-x]^2}\nonumber\\
&\simeq
N\sqrt{2N}\int_{\mathbb R}dy\,e^{-2\pi N(y-x)^2}
=N.  
\end{align}
The integral approximation is justified because the grid
spacing $1/N$ is much smaller than the Gaussian width
of order $N^{-1/2}$. 

\section{Resonant oscillator modes and interior cancellation}
\label{app3}
The companion subspace is the orthogonal complement of the exact global comb $|C\rangle$ within its eigenphase cluster. Let $V$ contain an orthonormal basis of this subspace and let $F$ contain an equal number of normalized, oscillator modes $|n\rangle_c$. To compare the two sets of states, the companion basis is rotated by a unitary matrix $R$ that minimizes $||VR-F||_{\mathrm F}$. If $V^\dagger F=X\Sigma Y^\dagger$ is the singular value decomposition, the minimizing rotation is $R=XY^\dagger$. The fidelity for each pair in Fig.~\ref{fig:fock-alignment} is 
\begin{equation}
F_j=\big|(F^\dagger VR)_{jj}\big|^2.
\end{equation}

%
The Husimi functions show how strongly the crystalline intensity is suppressed inside the island. To examine the interference behind this suppression, we use the Bargmann function
\begin{equation}
    B_\psi(z)
    = e^{|z|^2/2}\,{}_{\mathbb T}\langle\alpha|\psi\rangle,
\end{equation}
where $\alpha={(x+ip)}/{\sqrt{2}}$, $z={(x-ip)}/{\sqrt{2\hbar}}$. The corresponding Husimi function is
\begin{equation}
    H_\psi(x,p)=\frac{1}{N}e^{-|z|^2}\lvert B_\psi(z)\rvert^2.
\end{equation}
$B_\psi(z)$ preserves the phase of the coherent state overlap, the relative phase between the comb and the resonant modes governs their interference inside the island.

\begin{figure}
    \centering
    \includegraphics[width=0.6\linewidth]{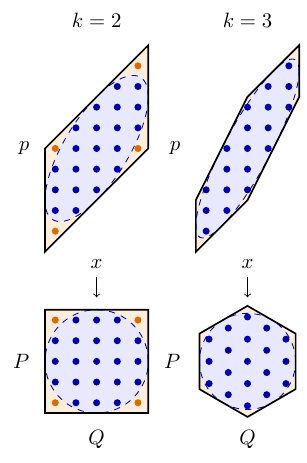}
    \caption{Lattice sites within the regular islands in torus
    coordinates $(x,p)$ (top) and oscillator coordinates $(Q,P)$ (bottom). The dashed curves mark the inscribed-disk cutoff in the two coordinate systems.}
    \label{fig:lattice-scheme}
\end{figure}

To identify which oscillator modes contribute to the comb amplitude, we expand its Bargmann function in the auxiliary coordinates $(Q,P)$ of Eq.~\eqref{eq:transform-coord}. With $z_{\mathrm c}=(Q-iP)/\sqrt{2\hbar}$, the normalized Fock mode $|n\rangle_{\mathrm c}$ has Bargmann function
\begin{equation}
    B_n(z_{\mathrm c})={z_{\mathrm c}^n}/{\sqrt{n!}}.
\end{equation}
At $k=2$, one iteration on the central branch rotates
$(Q,P)$ by $\pi/2$ clockwise, sending $z_{\mathrm c}$ to
$iz_{\mathrm c}$. For the combs considered here, the Bargmann amplitude transforms as $B_C(iz_{\mathrm c})=i^{n_0}B_C(z_{\mathrm c})$, where the comb eigenphase identifies the resonance class $n_0$ through Eq.~\eqref{eq:phase-k2}. Since $B_n(iz_{\mathrm c})=i^n B_n(z_{\mathrm c})$, only modes with $n\equiv n_0\pmod 4$ enter the Taylor expansion,
\begin{equation}
    B_C(z_{\mathrm c})
    =\sum_{j=0}^{\infty} b_{n_0+4j}\,B_{n_0+4j}(z_{\mathrm c}).
\end{equation}
At $k=3$, the corresponding selection rule is modulo three.

\begin{figure}
    \centering
    \includegraphics[width=0.9\linewidth]{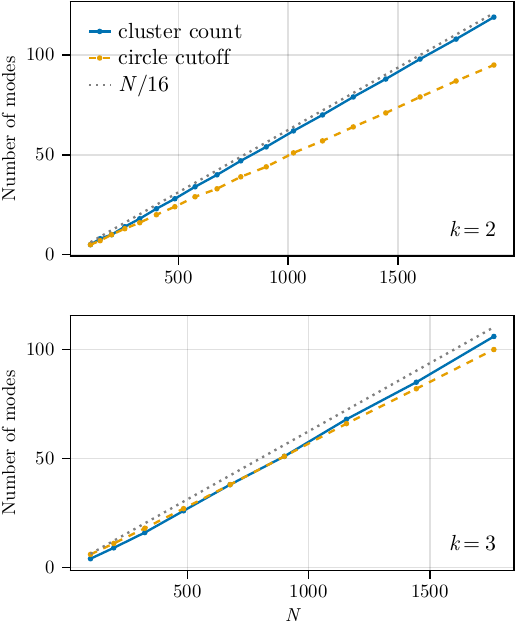}
    \caption{Number of cluster states except the comb state versus $N$ for $k=2$
    and $k=3$, compared with the inscribed-disk oscillator cutoff
    and the semiclassical estimate $N/16$ per resonance class
    based on the island area.}
    \label{fig:counts}
\end{figure}

Figure~\ref{fig:lattice-scheme} shows how the lattice sites within
the island transform from torus to oscillator coordinates.
We assess the amplitude fit over the full square or hexagonal island. At fixed \(N\), the partial sums converge uniformly over the closed island. Multiplying a partial sum by \(e^{-|z_{\mathrm c}|^2/2}\) gives the coherent state amplitude of the retained Fock modes. Subtracting it from the comb amplitude cancels the retained terms, leaving the contribution of the omitted modes. For example, at $k=2$ and
$N=100$, the comb eigenphase $\phi=\pi/4$ selects $n_0=1$. The five modes $n=1,5,9,13,17$ in Fig.~\ref{fig:fock-alignment} correspond to the first five terms. In the numerical fit, the coefficients of the retained modes are chosen to minimize the complex-amplitude error over the full island.

For the finite Fock mode fit, we use the inscribed-disk cutoff in Eq.~\eqref{eq:inscribed-disk-cutoff}. In oscillator coordinates, the disk covers about $91\%$ of the hexagonal island at $k=3$ and $79\%$ of the square island at $k=2$. Accordingly, the disk cutoff tracks the numerical companion count more closely at $k=3$, as shown in Fig.~\ref{fig:counts}. A semiclassical count based on the full island area gives approximately $N/16$ states per
resonance class for both maps.

\begin{figure}
    \centering
    \includegraphics[width=\linewidth]{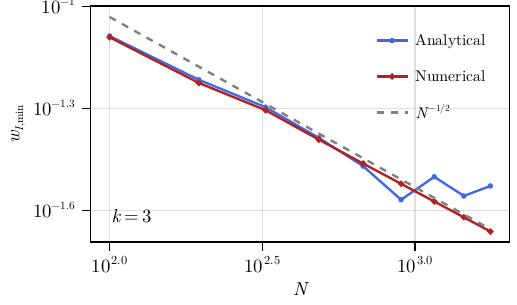}
    \caption{Residual island weight at $k=3$ for the analytical
Fock mode fit and the numerical fit. The dashed
line shows $N^{-1/2}$ scaling fitted to the numerical tail.}
    \label{fig:k3-analy}
\end{figure}

Figure~\ref{fig:k3-analy} compares the residual island weight from the analytical Fock modes  with the full cluster minimum at $k=3$, as already shown in Fig.~\ref{fig:island-weight-scaling}. The close agreement at intermediate $N$ supports the description of interior cancellation through resonant interference. 
At larger $N$, the Fock mode approximation leaves a greater
residual island weight than the minimum obtained over the full
resonant cluster. The additional cluster resonant states beyond the inscribed-disk cutoff allow more complete cancellation. They also improve the fit at $k=2$, where a fully analytical description of their contribution is beyond the scope of this work.

\section{Strong scarring and conditions for exact combs at $k=4$}
\label{app4}
At $k=4$, let $y=x-\tfrac12$ and $P=p-2y$. In these
coordinates, one iteration on the central branch is a shear
followed by reflection,
\begin{equation}
    (y,P)\longmapsto(y-P,P)\longmapsto(-y+P,-P).
\end{equation}
On $P=0$, the shear leaves $y$ unchanged and reflection sends
$y$ to $-y$. For $0<|y|<1/4$, the two points form a period-two
orbit on the line $p=2x-1$. As long as the trajectory stays on
the central branch, two iterations give
$(y,P)\mapsto(y-2P,P)$. A perturbation in $P$ thus produces a
displacement along the family that grows linearly with time.

In the quantum map, writing
$\psi(y)=e^{iy^2/\hbar}\widetilde\psi(y)$ implements the momentum
shift to $P$. Let $\widetilde U$ denote the Floquet operator
$U_N$ of Sec.~\ref{sec:quantization} in this representation.
For even $N$, periodic boundary conditions, and zero added
branch phases, its matrix elements for $x_j\in I_2$ are
\begin{align}
    (\widetilde U)_{j'j}
    &=e^{-iy'^2/\hbar}(U_N)_{j'j}e^{iy^2/\hbar}
    \nonumber\\
    &=\frac{e^{-i\pi/4}e^{i\pi N/2}}{\sqrt N}
      \exp\!\left[-i\pi N(y'+y)^2\right],
\end{align}
where $y=x_j-\tfrac12$ and $y'=x_{j'}-\tfrac12$, the factor $e^{i\pi N/2}$ comes from the constant $1/16$ in the reference potential of the central branch.

\begin{table}
    \centering
    \caption{Boundary twists $(\theta_x,\theta_p)$ and branch
    phases $(\alpha_1,\alpha_2,\alpha_3)$ supporting exact comb eigenstates at $k=4$. For even $m$, $\tau_m=0$ if $m\equiv0\pmod 4$ and $1/2$ if $m\equiv2\pmod 4$.}
    \label{tab:comb-phases-k4}
    \small
    \setlength{\tabcolsep}{3pt}
    \renewcommand{\arraystretch}{1.2}
    \begin{tabular}{@{}l|lc|cc@{}}
        & $N$ & $m$ & $(\theta_x,\theta_p)$
            & $(\alpha_1,\alpha_2,\alpha_3)$ \\
        \hline
        & $m^2$ or $2m^2$ & even & $(0,0)$ & $(0,0,0)$ \\
        & $m^2$ & even & $(0,\tau_m)$ & $(0,\pi/2,0)$ \\
        $k=4$ & $2m^2$ & even & $(0,\tau_m)$ & $(0,\pi/4,0)$ \\
        & $2m^2$ & any & $(0,0)$ & $(0,\pi,0)$ \\
        & $m^2$ & odd
            & $(\tfrac12,0)$ or $(\tfrac12,\tfrac12)$
            & $(0,\pi/2,0)$ \\
        & $2m^2$ & odd & $(0,\tfrac12)$ & $(0,0,0)$ \\
        \hline
    \end{tabular}
    \label{table2}
\end{table}

The shear $y\mapsto y-P$ is the inverse of $y\mapsto y+P$. Its quantum operator is therefore the adjoint of the forward shear operator, with the conjugate prefactor $e^{i\pi/4}/\sqrt N$. Composing it with reflection gives the
quadratic phase in the transformed matrix element above.
Comparing the prefactors fixes the overall phase of the \emph{local} central branch propagator,
\begin{equation}
    \widetilde U_{\mathrm c}
    =-i\,e^{i\pi N/2}\,
      \hat{\mathcal R}\exp (i\hat P^2/{2\hbar}),
\end{equation}
where $(\hat{\mathcal R}\widetilde\psi)(y)=\widetilde\psi(-y)$. On the period-two line $P=0$, the shear contributes unit phase.
With $U_N|\psi\rangle=e^{i\phi}|\psi\rangle$, the reflection
eigenvalues $+1$ and $-1$ give
\begin{equation}
    \phi_{+1}\equiv\frac{\pi N}{2}-\frac{\pi}{2},
    \
    \phi_{-1}\equiv\frac{\pi N}{2}+\frac{\pi}{2}
    \pmod{2\pi}.
\end{equation}
For even $N$, the two reference phases are $-\pi/2$ and $\pi/2$. At finite $N$, a scarred eigenstate has a nonzero spread in $P$ and can extend into the outer branches. Both effects can contribute
to the small deviations from the reference phases seen in Fig.~\ref{fig:k4}.

Table~\ref{tab:comb-phases-k4} summarizes the boundary twists
and branch phases that support exact comb eigenstates at $k=4$.
For even $m$, both $N=m^2$ and $N=2m^2$ support exact combs
under periodic boundary conditions with zero branch phases.
The table also lists additional choices for which the momentum
twist depends on $m\bmod 4$. For odd $m$, the $N=m^2$ combs occur with $\theta_x=\tfrac12$ and $\alpha_2=\pi/2$. For $N=2m^2$, they occur either with $\theta_p=\tfrac12$ and zero branch phases or with periodic boundary conditions and $\alpha_2=\pi$.

\bibliographystyle{apsrev4-2}
\bibliography{ref}

\end{document}